\ifdefined\XeTeXversion\else\pdfoutput=1\fi

\documentclass[pdflatex,sn-mathphys-num]{sn-jnl}

\usepackage{graphicx}%
\usepackage{multirow}%
\usepackage{amsmath,amssymb,amsfonts}%
\usepackage{amsthm}%
\usepackage{mathrsfs}%
\usepackage[title]{appendix}%
\usepackage{xcolor}%
\usepackage{textcomp}%
\usepackage{manyfoot}%
\usepackage{booktabs}%
\usepackage{algorithm}%
\usepackage{algorithmicx}%
\usepackage{algpseudocode}%
\usepackage{listings}%
\usepackage{float}
\usepackage{lineno}

\usepackage{rotating}   

\theoremstyle{thmstyleone}%
\theoremstyle{thmstyletwo}%

\theoremstyle{thmstylethree}%

\newcounter{suppnote}
\newcommand{\suppnote}[1]{%
  \refstepcounter{suppnote}%
  \bigskip\noindent\textbf{Supplementary Note \arabic{suppnote}: #1}\par\nobreak\smallskip}

\begin{document}

\title[DeepRisk]{DeepRisk: An end-to-end AI framework linking climate model output to asset-level infrastructure risk}

\author[1,4]{\fnm{Moein} \sur{Darman}}
\author[2,3,4]{\fnm{Sena} \sur{Mursel}}
\author[4]{\fnm{Rohit} \sur{Vuppala}}
\author[4]{\fnm{Subhashis} \sur{Hazarika}}
\author[4]{\fnm{Hon Yung} \sur{Wong}}
\author*[2,3]{\fnm{Sushreyo} \sur{Misra}}\email{sum223@lehigh.edu}
\author*[1]{\fnm{Ashesh} \sur{Chattopadhyay}}\email{aschatto@ucsc.edu}

\affil*[1]{\orgdiv{Applied Mathematics}, \orgname{University of California, Santa Cruz}, \orgaddress{\city{Santa Cruz}, \state{CA}, \country{USA}}}

\affil*[2]{\orgdiv{Department of Civil and Environmental Engineering}, \orgname{Lehigh University}, \orgaddress{\city{Bethlehem}, \state{Pennsylvania}, \country{US}}}

\affil[3]{\orgdiv{Center for Catastrophe Modeling and Resilience}, \orgname{Lehigh University}, \orgaddress{\city{Bethlehem}, \state{Pennsylvania}, \country{US}}}

\affil[4]{\orgdiv{Space Data Frontier Research Center}, \orgname{Fujitsu Research of America Inc.}, \orgaddress{\city{Santa Clara}, \state{CA}, \country{US}}}

\abstract{Climate risk assessments for infrastructure chain a climate model, a downscaling method, and a damage model, where each component is validated on its own. Whether this guarantees a reliable risk estimate remains untested. Here, we introduce DeepRisk, an end-to-end framework that projects climate model outputs to about 25~km with a diffusion model and to about 3~km over the contiguous United States with a Transformer-based regression model, and to heat and pluvial-flood risk for the roads, bridges, and railways of Galveston County, Texas, where precipitation is converted to inundation depth by a physics-based hydrodynamic flood model. We apply it to the physics-based Community Earth System Model and to two artificial intelligence climate emulators, LUCIE-3D and ACE2, under control forcing and a uniform 4~K increase in sea surface temperature. Under control forcing, the downscaled temperature fields of all models agree with reanalysis and the heat-risk estimates agree with each other. Yet under ocean warming, with identical downscaling and risk models, the physics-based model warms the region, one emulator barely responds, and the other cools. The change in expected downtime differs in sign across models for both hazards, while a regional precipitation bias in one emulator grows into a sixfold difference in baseline flood risk. Differences that are small or invisible in each component are amplified along the chain. Component-level accuracy therefore does not determine the accuracy of a risk estimate, and climate risk pipelines must be evaluated end to end, on the asset-level quantity that informs the decision.}


\makeatletter
\gdef\corrauthemail{\textcolor{blue}{aschatto@ucsc.edu};\ \textcolor{blue}{sum223@lehigh.edu}}
\makeatother
\maketitle

\section{Introduction}\label{sec:introduction}

Heat and flooding damage transportation infrastructure. Heatwaves buckle rail tracks and degrade pavement \citep{chinowsky2013roads, nemry2012climate}, while extreme precipitation floods roads and disrupts traffic \citep{pregnolato2017impact}. In the United States, the annual cost of climate change impacts on rail, roads, and coastal development is projected to reach hundreds of billions of dollars by the end of this century under high emissions without adaptation \citep{neumann2021climate}. Both hazards are expected to change as the climate warms, yet stakeholders such as transportation agencies and asset managers need that change expressed not as a regional average but for individual assets, for example a bridge, a rail segment, or a stretch of highway.

Civil engineering research has produced analytical, experimental, and probabilistic methods for assessing the vulnerability and resilience of transportation infrastructure under natural hazards, for single assets as well as for networks \citep{padgett2008methodology, karamlou2015computation, sun2020resilience, deco2011risk}. Central to these methods is the fragility curve, which gives the probability that an asset exceeds a damage state as a function of a hazard intensity measure. Fragility curves have been derived for highway and railway bridge classes under seismic and scour loading \citep{misra2019seismic, kameshwar2018parameterized} and reviewed across hazards and transport asset classes \citep{argyroudis2019fragility}, while restoration-time models calibrated from expert elicitation or historical events convert physical damage into downtime \citep{misra2020expert}. Life-cycle and network-scale frameworks build on both to manage deteriorating infrastructure under lifetime hazards \citep{yang2019life}, to prioritize post-disaster intervention \citep{bocchini2012optimal}, and to manage bridge networks under climate change \citep{frangopol2022bridge}. All of these models, however, take the hazard at the asset as a given input, which most applications obtain from historical event records or from climate projections too coarse to resolve exposure at the asset.

The challenge in predicting the hazard at the level of an asset lies in the spatial resolution at which extreme events must be resolved. General circulation models (GCMs) typically run on grids of 50 to 100~km, which do not resolve the local temperature extremes, terrain-forced precipitation, and urban heat islands that determine damage to an asset \citep{rummukainen2010state}. Regional climate models close this gap through dynamical downscaling, but at a computational cost that makes it intractable to run the multiple ensembles needed for uncertainty quantification \citep{giorgi2019thirty}. Statistical downscaling is cheaper, though it is less reliable outside the conditions to which it was fitted, e.g., a warmer climate, and it often fails to reproduce the fine-scale (high-wavenumber) variability and the extremes that determine damage \citep{maraun2018statistical}. These limitations motivate downscaling frameworks based on deep learning.

Machine learning has changed both ends of this problem. Artificial intelligence (AI) weather models such as Pangu-Weather \citep{bi2023pangu}, GraphCast \citep{lam2023graphcast}, GenCast \citep{price2024gencast}, FourCastNet \citep{pathak2022fourcastnet}, and NeuralGCM \citep{kochkov2024neuralgcm} now match or exceed the forecast skill of operational numerical weather prediction, and AI climate emulators extend the approach to multi-decadal simulation at a small fraction of the cost of a GCM. Among them, LUCIE \citep{guan2024lucie}, its three-dimensional successor LUCIE-3D \citep{lucie_ref}, and ACE2 \citep{ace2_ref} remain stable over long integrations, and the latter two have been evaluated under perturbed forcing. A recent intercomparison of AI climate models under the protocol of the Atmospheric Model Intercomparison Project (AMIP) found that they simulate the historical climate about as well as a physics-based model, yet their predictions diverge in out-of-sample generalization tests \citep{henn2026aimip}. Meanwhile, generative models, including generative adversarial networks \citep{harris2022generative} and score-based diffusion models \citep{karras2022edm, mardani2024residual}, have been applied to the downscaling of atmospheric fields, where they generate fine-scale structure from coarse inputs. These two lines of work have recently begun to be integrated. LUCIE output has been downscaled to about 25~km with a diffusion model \citep{guan2026downscaling}, and HiRO-ACE pairs a stochastic version of ACE2 with diffusion-based downscaling to generate 3~km precipitation fields, including tropical cyclones \citep{perkins2025hiroace}. Yet these emulator-downscaling pipelines have so far been evaluated on the downscaled climate itself, not on the infrastructure risk derived from it.

A climate risk assessment is therefore a chain of models in which each link is evaluated separately, with a climate model or emulator judged on its global climatology and variability, a downscaling model on its agreement with a high-resolution reference, and a fragility model on damage data for its asset class. None of these evaluations is made on the quantity that stakeholders use in their decisions, namely the expected damage or downtime of an asset under a changed climate. It thus remains unknown whether an emulator that passes its own evaluation, once fed through a downscaling cascade, gives a regional response to forcing that agrees with that of a physics-based GCM. Nor is it known how a disagreement, or a bias that appears small in a climatology, alters the risk estimate after passing through the threshold behavior of a fragility curve. Both questions need answers before emulator-generated scenarios inform infrastructure decisions.

\begin{figure*}[tbp]
\centering
\includegraphics[width=1\textwidth]{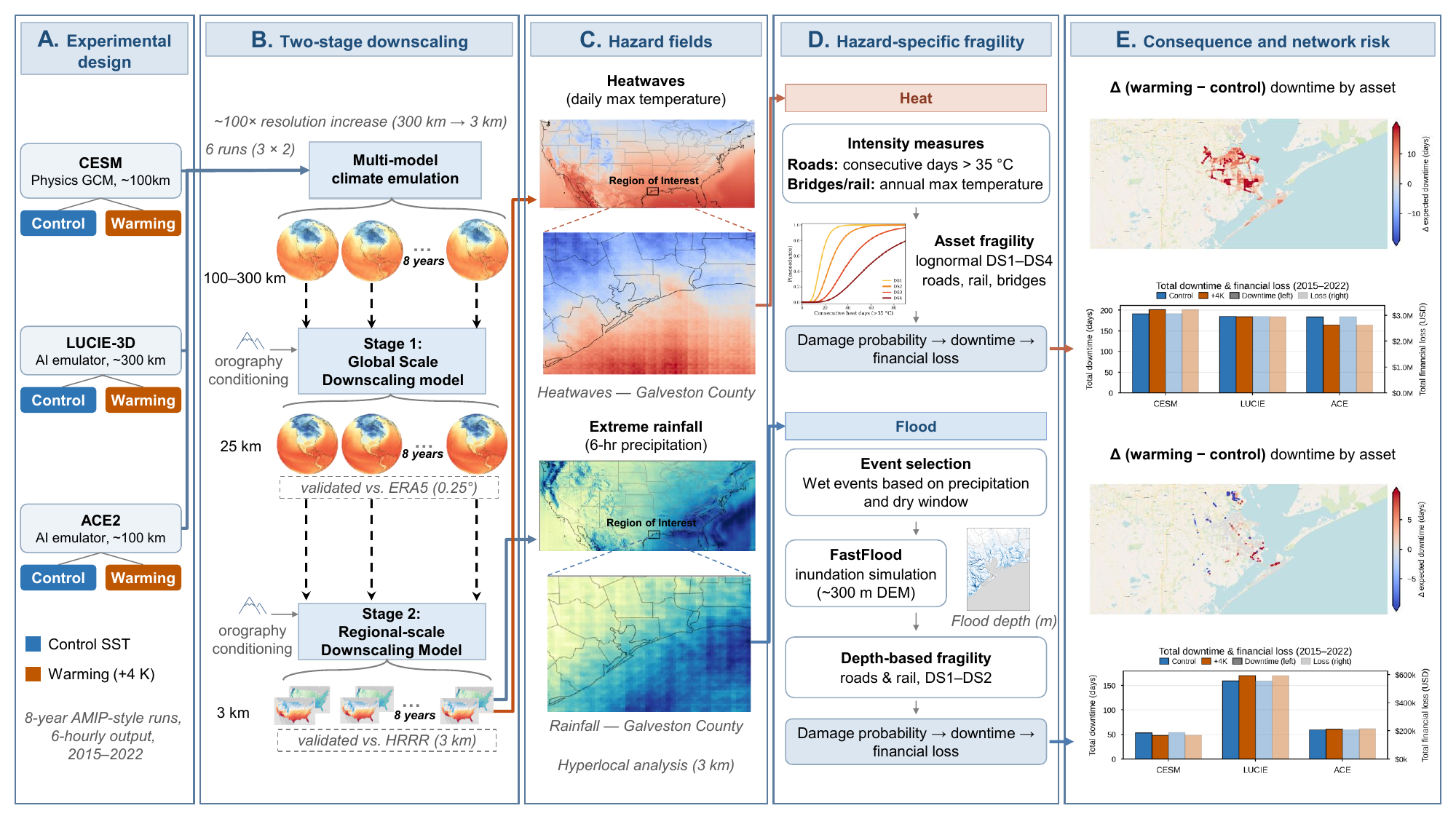}
\caption{\textbf{The DeepRisk framework.}
\textbf{(A)}~Experimental design. CESM (about 100~km), LUCIE-3D (about 300~km), and ACE2 (about 100~km) are each run under a control scenario and a spatially uniform $+4$~K SST perturbation, giving six 8-year runs with 6-hourly output over 2015--2022.
\textbf{(B)}~Two-stage downscaling. A score-based diffusion model downscales the coarse global fields to 25~km (Stage~1, reference ERA5 \citep{hersbach2020era5}). A Transformer-based regression model downscales the projections over CONUS to about 3~km (Stage~2, reference HRRR \citep{dowell2022hrrr}). Orography is a conditioning input at both stages.
\textbf{(C)}~Hazard fields at 3~km, daily maximum temperature and 6-hour precipitation, with the Galveston County study region enlarged.
\textbf{(D)}~Fragility. For heat (top), the intensity measure is the number of days above 35\,\textdegree{}C in the longest merged heat-wave event for roads and the annual maximum daily temperature for bridges and railways, with four damage states (DS1--DS4). For flood (bottom), each 6-hour precipitation window drives a FastFlood inundation simulation on a grid of about 300~m, windows are grouped into wet events, and the event-peak depth at each road and railway asset is the input to depth-based fragility curves with two damage states (DS1--DS2).
\textbf{(E)}~Consequences. Asset-level difference in expected downtime between the $+4$~K and control runs (map), and cumulative expected downtime and financial loss over 2015--2022 for each model and scenario (bars).}\label{fig:schematic}
\end{figure*}

Here, we present DeepRisk, a framework that connects a climate model, a two-stage deep learning downscaling cascade, and a probabilistic infrastructure risk model (Fig.~\ref{fig:schematic}). We run three climate models, the physics-based Community Earth System Model (CESM) and the emulators LUCIE-3D and ACE2, under a control scenario and under a uniform $+4$~K sea surface temperature (SST) perturbation. A pretrained score-based diffusion model first downscales each global output to about 25~km, after which a Transformer-based regression model downscales the projections over the contiguous United States (CONUS) to about 3~km. The 3~km temperature and precipitation fields then drive lognormal fragility and consequence models for the roads, bridges, and railways of Galveston County, Texas, with flood depth computed by a rain-on-grid hydrodynamic model. Because the downscaling and risk models are identical for all three climate models, any difference in the risk estimates originates in the climate model.

We find that under control forcing every component of the chain passes its evaluation, as the downscaled temperature climatologies of the three climate models agree with the reanalysis and with each other, and the heat-risk totals agree to within a few percent. Under $+4$~K forcing, however, the models separate. The CESM-driven temperature field warms over CONUS, the LUCIE-3D-driven field barely responds, and the ACE2-driven field cools, with the change in expected heat-related downtime taking the sign of the temperature response. Expected flood-related downtime increases with CESM but decreases with both emulators, while a regional wet bias in the downscaled LUCIE-3D precipitation grows into a sixfold difference in control-scenario flood downtime. For both hazards, the spread across climate models exceeds the change caused by warming in any one of them. The evaluation of individual components therefore does not indicate the reliability of the risk estimate, and a climate risk pipeline instead has to be evaluated end to end, on the asset-level quantity that informs the decision.

\section{Methods}\label{sec:methods}

Figure~\ref{fig:schematic} shows the workflow. Below, we describe the reference data, the climate models and the SST perturbation, the two downscaling stages, the study region, and the heat and flood risk models.

\subsection{Reference data}\label{sec:data}

The ERA5 reanalysis \citep{hersbach2020era5} is used here on its global 0.25\textdegree{} grid (about 25~km) at 6-hourly intervals. Stage~1 is trained and validated on ERA5, which also gives the initial conditions for the emulator runs. The High-Resolution Rapid Refresh (HRRR) analysis \citep{dowell2022hrrr} is a convection-permitting dataset at about 3~km over CONUS, on which Stage~2 is trained and validated. Supplementary Note~1 and Supplementary Table~5 give the grids, the variables, and the use of each dataset.

\subsection{Climate models and SST perturbation}\label{sec:models}

CESM version 2.1.5 \citep{danabasoglu2020cesm2} is a physics-based GCM, run here in an atmosphere-only configuration on a grid of about 100~km (192$\times$288) with prescribed SST and sea ice. LUCIE-3D \citep{lucie_ref} and ACE2 \citep{ace2_ref} are AI climate emulators built on the Spherical Fourier Neural Operator architecture and trained on ERA5. LUCIE-3D runs on a T30 Gaussian grid (48$\times$96, about 300~km) and ACE2 on a Gaussian grid of about 100~km (180$\times$360), each with eight vertical levels. All three predict 6-hourly temperature, specific humidity, wind, and precipitation. Note that these are the configurations used in this study rather than the full capability of each model (Supplementary Note~2 and Supplementary Table~6).

Each model is run twice under the AMIP protocol, which has also been adopted for the intercomparison of AI climate models \citep{henn2026aimip}, once as a control run with unperturbed SST and once as a perturbation run in which a spatially uniform $+4$~K anomaly is added to the SST. The anomaly is applied to the ocean surface only, while land surface temperature responds freely. Within each model, the two runs are otherwise identical, so their difference is the atmospheric and land response to the imposed ocean warming. The implementation, however, differs between the emulators and CESM. LUCIE-3D and ACE2 are forced with interannually varying SST derived from ERA5, with the anomaly blended into coastal land cells, whereas the CESM data-ocean component uses a repeating monthly SST climatology with the anomaly added (Supplementary Note~3). Each run starts on 1~January~2015 and covers 2015--2022 (about 11{,}700 6-hourly timesteps). All eight years are analyzed, with no spin-up period discarded.

\subsection{Two-stage downscaling}\label{sec:downscaling}

From the coarsest model grid (about 300~km) to the 3~km target, the grid spacing decreases by a factor of about 100, which the pipeline divides into a stochastic global stage and a deterministic regional stage (Table~\ref{tab:pipeline}).

\begin{table*}[t]
\centering
\caption{Specifications of the two-stage downscaling pipeline. $T_{2\mathrm{m}}$ is 2-meter temperature, $q$ specific humidity, $u$ and $v$ the horizontal wind components, and $P$ the 6-hour accumulated precipitation.}\label{tab:pipeline}
\small
\begin{tabular}{lp{4.3cm}p{4.9cm}}
\hline
\textbf{Property} & \textbf{Stage~1 (diffusion)} & \textbf{Stage~2 (Transformer)} \\
\hline
Architecture        & Score-based diffusion, U-Net & U-Net with Transformer bottleneck \\
Input resolution    & Model-native, 48$\times$96 to 192$\times$288 & 25~km, cropped to CONUS (96$\times$232) \\
Output resolution   & 25~km global (720$\times$1440) & About 3~km, CONUS (960$\times$1560) \\
Variables           & $T_{2\mathrm{m}}$, $q$, $u$, $v$, $P$ & $T_{2\mathrm{m}}$, $P$ \\
Conditioning        & Surface geopotential & HRRR orography \\
Preprocessing       & Log-transform of $P$, standardization & Bicubic upsampling, standardization \\
Normalization       & ERA5 & Input ERA5, output HRRR \\
Training target     & ERA5 & HRRR \\
Inference           & 35-step posterior sampling & Single forward pass \\
\hline
\end{tabular}
\end{table*}

\subsubsection{Stage 1: global diffusion model}\label{sec:edm}

Stage~1 is the posterior-sampling diffusion model of \citet{guan2026downscaling}, which uses the diffusion formulation of \citet{karras2022edm} and was built to downscale LUCIE output from about 300~km to about 25~km. We use the pretrained model without retraining or fine-tuning, applying it at inference to the coarse fields of all three climate models. Precipitation is log-transformed and all channels are standardized with ERA5 statistics, after which the network generates the 720$\times$1440 field by posterior sampling. A bilinear downsampling operator serves as the measurement model, keeping the generated field consistent with the coarse input, while surface geopotential is a conditioning channel. Supplementary Note~4 and Supplementary Tables~1 and~2 give the architecture, the transforms, and the sampler constants.

\subsubsection{Stage 2: regional Transformer model}\label{sec:l2}

Stage~2 downscales the 25~km output of Stage~1 over CONUS to about 3~km with a deterministic regression model, a U-Net encoder--decoder with a Transformer bottleneck (Supplementary Note~5). The temperature and precipitation channels of the Stage~1 output are cropped to CONUS (96$\times$232 cells), upsampled to the HRRR grid (960$\times$1560) by bicubic interpolation, and standardized with ERA5 statistics (Supplementary Table~3). HRRR terrain elevation, standardized to zero mean and unit variance, is a third input channel and gives the model the terrain that the coarser input lacks. The output is denormalized with HRRR statistics, so regional precipitation is in millimeters of 6-hour accumulation.

The model is trained by supervised regression on paired ERA5 inputs and HRRR targets. The loss is the mean squared error in grid space plus a spectral term that penalizes differences in the two-dimensional Fourier amplitude spectrum, with weight $\lambda_{\text{FFT}} = 0.1$.

\subsection{Study region and assets}\label{sec:risk}

The risk assessment covers the transportation network of Galveston County, Texas, which comprises 5{,}463 road segments, 238 bridges, and 1{,}200 railway segments. We chose the county because it is exposed to both hazards. The Federal Emergency Management Agency National Risk Index rates the county's risk from hurricanes and from inland flooding as relatively high \citep{fema2024nri}, while at the primary climate station of the Houston--Galveston region the average August high temperature is 35\,\textdegree{}C and about 110 days per year reach 32\,\textdegree{}C (90\,\textdegree{}F) \citep{noaa2024houston}. Moreover, its flat, low-lying terrain floods mainly by direct rainfall rather than by channel overflow, which matches the rain-on-grid flood model of Section~\ref{sec:risk_flood}, and an asset inventory at segment level was available for its roads, bridges, and railways.

For each asset, the risk model computes damage-state probabilities, expected downtime, and expected financial loss per event or year, and accumulates them over the eight years. Heat intensity measures come from the 3~km daily maximum temperature, taken over the bounding box 28.5--30.5\textdegree{}N, 96.0--93.0\textdegree{}W. Flood intensity measures come from inundation depths computed from the 3~km precipitation. The aggregate values reported in the Results are the sum over asset classes of the expected downtime or loss averaged over the assets of each class.

\subsection{Heat risk model}\label{sec:risk_heat}

\subsubsection{Intensity measures}\label{sec:im}

The heat intensity measure (IM) depends on the damage mechanism.

Prolonged heat ruts asphalt road surfaces. The road IM is therefore the length in days of the longest heat-wave event in each calendar year, where a heat-wave day is a day whose maximum temperature exceeds 35\,\textdegree{}C. Two hot spells separated by fewer than 21~days are merged into one event, whose length counts the hot days only. Spells are merged because rutting is irreversible, so cooler days between spells bring no recovery. Moreover, state departments of transportation report pavement condition, including rutting, once per year under the National Performance Management Measures of the Federal Highway Administration \citep{fhwa2017pavement}, so spells within one reporting cycle act on the pavement as a single loading event.

Peak temperature, in contrast, drives thermal buckling, so the IM for bridges and railways is the annual maximum daily temperature. Thermal expansion of concrete bridge decks can disengage bearings and fail expansion joints \citep{ma2025mitigation}, and compressive stress in continuously welded rail can buckle the track when the rail temperature rises well above its neutral temperature \citep{kish2005improved}. Each asset takes the IM of the nearest 3~km grid cell.

\subsubsection{Fragility model}\label{sec:fragility}

Damage is modeled with lognormal fragility curves. For damage state (DS) $k$, the probability of reaching or exceeding that state given an IM value $x$ is
\begin{equation}\label{eq:fragility}
  P(\text{DS} \ge k \mid x)
    = \Phi\!\left(\frac{\ln x - \ln m_k}{\beta_k}\right),
\end{equation}
where $m_k$ is the median capacity, $\beta_k$ the lognormal dispersion, and $\Phi$ the standard normal cumulative distribution function. The probability of each damage state is the difference of successive exceedance probabilities,
\begin{equation}\label{eq:exact_ds}
  P(\text{DS} = k) = P(\text{DS} \ge k) - P(\text{DS} \ge k{+}1),
  \quad P(\text{DS} = 0) = 1 - P(\text{DS} \ge 1),
\end{equation}
with $P(\text{DS} \ge k{+}1) = 0$ for the highest state.

Heat has four damage states for each asset class, from minor surface or thermal distress (DS1) to major structural damage (DS4). Table~\ref{tab:fragility} lists their medians and dispersions. The values are representative of each asset class and are intended for screening a regional portfolio. Since they are not calibrated to individual assets, the risk metrics are relative indicators across models, scenarios, and locations.

\begin{table}[htbp]
\centering
\caption{Lognormal fragility parameters of Eq.~\ref{eq:fragility}. The heat IM is the longest merged run of days above 35\,\textdegree{}C for roads and the annual maximum daily temperature for bridges and railways. The flood IM is the event-peak flood depth.}\label{tab:fragility}
\small
\begin{tabular}{lllp{4.6cm}rr}
\hline
\textbf{Hazard} & \textbf{Asset} & \textbf{DS} & \textbf{Physical meaning} & \textbf{Median $m_k$} & \textbf{$\beta_k$} \\
\hline
Heat & Road & 1 & Shallow rutting, cosmetic, ride quality unaffected & 16~d & 0.35 \\
     &      & 2 & Measurable rut depth, ride quality degraded, routine maintenance & 25~d & 0.40 \\
     &      & 3 & Pronounced rut depth, ponding and hydroplaning risk, patching or resurfacing & 40~d & 0.45 \\
     &      & 4 & Deep permanent deformation, full-depth reconstruction & 60~d & 0.50 \\
\hline
Heat & Bridge, rail & 1 & Increased expansion-joint movement (bridge) or elevated compressive stress (rail), no visible damage & 35\,\textdegree{}C & 0.35 \\
     &      & 2 & Joint-seal degradation or early bearing displacement (bridge), incipient lateral misalignment (rail), inspection or minor maintenance & 45\,\textdegree{}C & 0.40 \\
     &      & 3 & Bearing disengagement risk (bridge), buckling onset with speed restriction (rail) & 55\,\textdegree{}C & 0.45 \\
     &      & 4 & Expansion-joint or bearing failure (bridge), track buckling with line closure (rail) & 65\,\textdegree{}C & 0.50 \\
\hline
Flood & Road & 1 & Surface erosion and pothole formation under sustained inundation & 0.50~m & 0.40 \\
      &      & 2 & Base saturation failure, washout, embankment undermining, major reconstruction & 1.00~m & 0.50 \\
\hline
Flood & Rail & 1 & Ballast saturated and displaced, minor track geometry deviation & 0.21~m & 0.46 \\
      &      & 2 & Ballast fully displaced, embankment erosion or failure, structural misalignment & 0.22~m & 0.525 \\
\hline
\end{tabular}
\end{table}

\subsubsection{Consequence model}\label{sec:consequence}

Each damage state $k$ has a mean restoration time $\bar{r}_k$ in days and a mean direct financial loss $\bar{\ell}_k$ in US dollars (Table~\ref{tab:consequence}). With $K$ the number of damage states, the expected consequences per asset are
\begin{equation}\label{eq:consequence}
  \mathbb{E}[\text{downtime}]
    = \sum_{k=0}^{K} P(\text{DS}=k)\,\bar{r}_k,
  \qquad
  \mathbb{E}[\text{loss}]
    = \sum_{k=0}^{K} P(\text{DS}=k)\,\bar{\ell}_k.
\end{equation}
The restoration times and losses are fixed, so the damage-state probabilities are the only source of uncertainty in the consequence estimate.

\begin{table}[h]
\centering
\caption{Mean restoration time and direct financial loss per damage state, used in Eq.~\ref{eq:consequence}. DS0 (no damage) has zero restoration time and zero loss for every hazard and asset.}\label{tab:consequence}
\begin{tabular}{lllrr}
\hline
\textbf{Hazard} & \textbf{Asset} & \textbf{DS} & \textbf{Restoration time (days)} & \textbf{Financial loss (USD)} \\
\hline
Heat  & Road, bridge, rail & 1 & 7  & 100{,}000     \\
      &                    & 2 & 14 & 200{,}000     \\
      &                    & 3 & 30 & 500{,}000     \\
      &                    & 4 & 60 & 1{,}000{,}000 \\
\hline
Flood & Road & 1 & 2  & 1{,}000  \\
      &      & 2 & 10 & 5{,}000  \\
\hline
Flood & Rail & 1 & 3  & 5{,}000  \\
      &      & 2 & 14 & 50{,}000 \\
\hline
\end{tabular}
\end{table}

\subsubsection{Multi-year accumulation}\label{sec:multiyear}

The heat fragility is evaluated once per asset and year, with the years treated as independent. We assume inspection and repair twice a year, so that damage from one summer is repaired before the next and each annual IM acts on a restored asset. Because the 21-day merging window of Section~\ref{sec:im} is shorter than one inspection interval, no heat-wave event spans two intervals. With $x_i$ the IM in year $i$ and $N = 8$ years, the probability that an asset is damaged at least once is
\begin{equation}\label{eq:cumul_prob}
  P_{\text{cumul}} = 1 - \prod_{i=1}^{N} \bigl(1 - P_{\text{any},i}\bigr),
  \qquad P_{\text{any},i} = P(\text{DS} \ge 1 \mid x_i).
\end{equation}
Expected downtime and financial loss are summed over the years,
\begin{equation}\label{eq:cumul_sum}
  \mathbb{E}[\text{downtime}]_{\text{cumul}}
    = \sum_{i=1}^{N} \mathbb{E}[\text{downtime}]_i,
  \qquad
  \mathbb{E}[\text{loss}]_{\text{cumul}}
    = \sum_{i=1}^{N} \mathbb{E}[\text{loss}]_i.
\end{equation}
Fragility models normally apply to single events. Here, the bridge and railway IM is annual by definition and the road IM is the longest event of the year, so both mechanisms yield annual values that can be accumulated together.

\subsection{Flood risk model}\label{sec:risk_flood}

The flood IM is inundation depth, which the climate models do not produce, so a hydrodynamic model converts the downscaled precipitation to depth before the fragility model is applied.

\subsubsection{Precipitation events}\label{sec:precip_events}

Only pluvial flooding from short-duration rainfall is considered. For each of the six runs, every 6-hour window of 2015--2022 with non-negligible rainfall is simulated with the hydrodynamic model (Section~\ref{sec:fastflood}). Windows are then grouped into events. A window is wet when the maximum precipitation over land reaches 15~mm in 6~hours and the area receiving at least 15~mm covers at least 1\% of the land in the domain (216~km$^2$ of 21{,}642~km$^2$). The 15~mm threshold corresponds to the lower limit of the moderate rain class of the World Meteorological Organization, 2.5~mm\,h$^{-1}$, sustained over the window \citep{wmo2024guide}. Wet windows separated by a dry period of 24~hours or less belong to the same wet event. Because the rule is the same for all six runs, a difference in the number of wet events between models or between scenarios reflects the precipitation fields alone, and the risk estimate accounts for a change in event frequency under warming. Supplementary Table~7 lists the counts.

\subsubsection{Hydrodynamic simulation}\label{sec:fastflood}

Each window is simulated independently with the rain-on-grid model FastFlood \citep{van2023breakthrough}, with no inundation carried from one window to the next. The domain is defined hydrologically so that every assessed asset drains a catchment that lies inside it (Supplementary Note~6). The terrain is a digital elevation model at about 300~m, with surface roughness and infiltration capacity assigned from land cover, while channels narrower than a grid cell follow regional hydraulic-geometry relations that set width and depth from upstream drainage area. Antecedent soil moisture follows a monthly climatology, which represents its seasonal cycle but not its variation from event to event. Rainfall is applied uniformly in time over the window, for which the model estimates the peak depth rather than the time evolution of the flood. Inflow from rivers that enter the domain is excluded, because no assessed asset lies next to a river channel. Since the configuration is identical for the six runs, its biases are common to all of them. Supplementary Note~7 gives the grid, data sources, parameter values, and tests.

\subsubsection{Intensity measure}\label{sec:flood_im}

The flood IM is the event-peak depth in meters at the asset centroid. For each simulated window, the asset takes the depth of the 305.7~m FastFlood cell that contains its centroid. The IM of a wet event is the maximum depth over its windows, so an event that spans several windows is counted once, whereas a simulated window outside any wet event in which an asset is inundated is treated as a single-window event, which retains isolated inundation. The fragility of Eq.~\ref{eq:fragility} is applied once per event.

Flood risk is computed for roads and railways only, because bridge decks stand above the overland flow that the model simulates and bridge damage is governed by scour and hydrodynamic pressure in the channel, which the depth fields do not represent. Bridge flood fragility would require channel-resolved hydraulic modeling.

\subsubsection{Fragility and consequence parameters}\label{sec:flood_fragility}

Flood has two damage states (Table~\ref{tab:fragility}). We found no published flood fragility model for roads, so the road parameters are anchored to empirical depth--damage data \citep{habermann2018damage}. The rail parameters follow \citet{tsubaki2016development}, who fitted fragility curves for scour of at-grade track under overtopping flow. DS1 uses their combined ballast-and-embankment scour curve and DS2 their embankment-scour curve. The two medians are nearly equal because ballast and embankment scour occurred over overlapping depth ranges in the floods they analyzed. With these parameters, the DS1 exceedance probability is the larger of the two for depths above 0.15~m.

The flood consequence parameters differ by asset type (Table~\ref{tab:consequence}). Road repair after inundation is usually resurfacing or patching, whereas rail repair requires re-ballasting and realignment of the track, the cost of which \citet{kellermann2015estimating} estimated for an Austrian railway line. Since no restoration-time or cost data were available for the Galveston County network, the flood values, like the heat values, are representative means that preserve the ordering of road and rail costs rather than asset-specific estimates.

\subsubsection{Multi-year accumulation}\label{sec:flood_multiyear}

Within each year, the probability of at least one damaging event is computed over all events of that year, wet events and single-window events alike, in the form of Eq.~\ref{eq:cumul_prob}. Expected downtime and loss are summed over the events. The annual values are then accumulated over the eight years with Eqs.~\ref{eq:cumul_prob} and~\ref{eq:cumul_sum}. Each event acts on an undamaged asset.

\section{Results}\label{sec:results}

All six runs were passed through both downscaling stages and both risk models. We follow the chain in order, from the downscaled climate at 25~km and at 3~km to the heat and flood risk in Galveston County. At each stage, we first report the control-scenario evaluation against the reference and then the response to $+4$~K, defined as $+4$~K minus control, which is the response of the land and atmosphere to the prescribed ocean warming.

\subsection{Global downscaling at 25~km}\label{sec:res_global}

\begin{figure*}[tbp]
\centering
\includegraphics[width=0.9\textwidth]{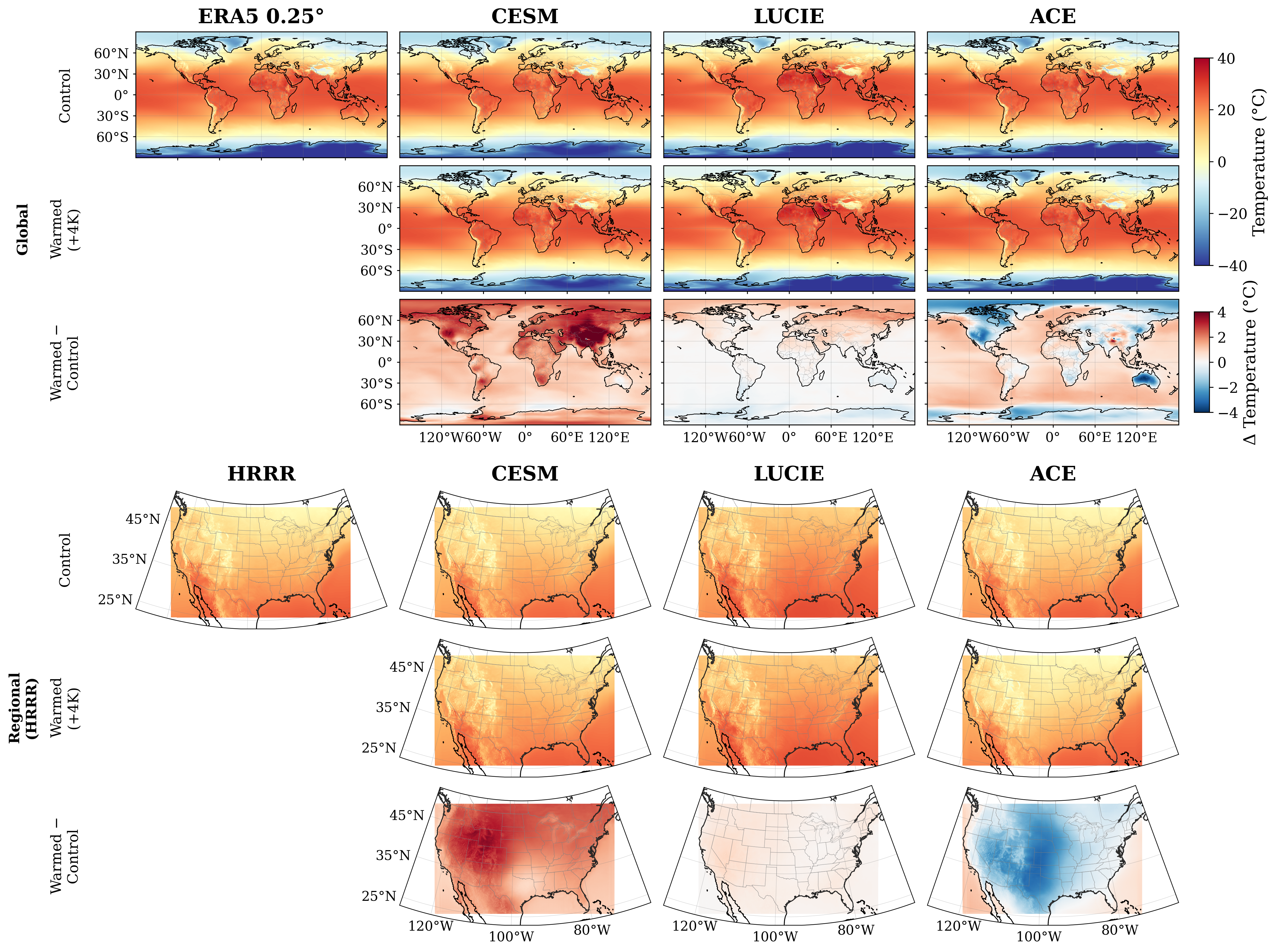}
\caption{\textbf{Two-meter temperature climatology, 2015--2022, at both downscaling stages.} Top block (global): time-mean temperature at 25~km from ERA5 (reference, control only) and from CESM, LUCIE-3D, and ACE2 after Stage~1. Bottom block (regional): the same fields downscaled to 3~km over CONUS by Stage~2, with HRRR as reference. In each block, the rows are the control run, the $+4$~K run, and their difference ($+4$~K minus control). No reference exists for the $+4$~K scenario. Panel titles abbreviate LUCIE-3D as LUCIE and ACE2 as ACE. Color scales are $-40$ to $40$\,\textdegree{}C for the fields and $\pm4$\,\textdegree{}C for the differences, in both blocks.}\label{fig:temp_clim}
\end{figure*}

\begin{figure*}[tbp]
\centering
\includegraphics[width=0.9\textwidth]{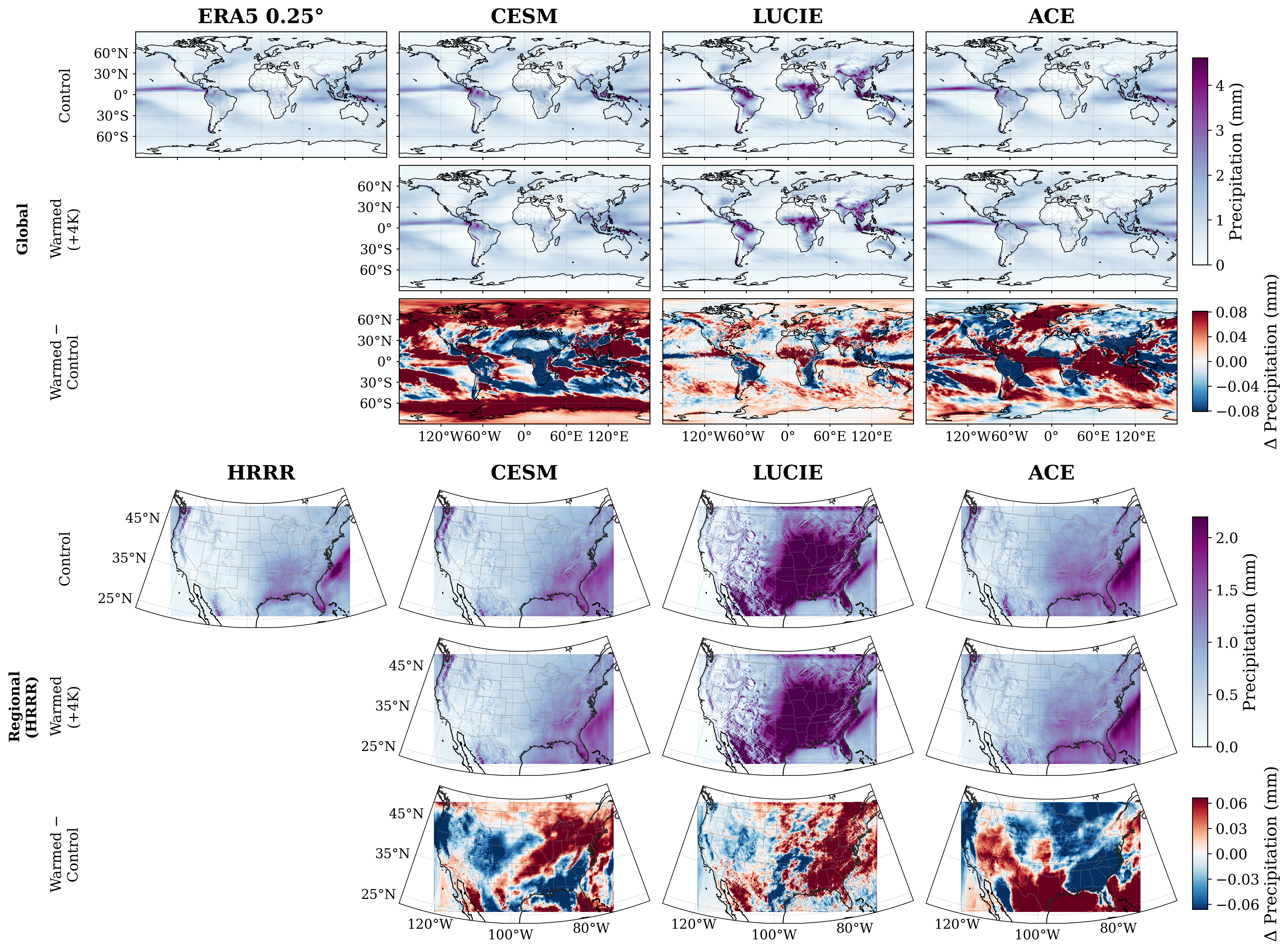}
\caption{\textbf{Six-hour accumulated precipitation climatology, 2015--2022, at both downscaling stages.} Layout as in Fig.~\ref{fig:temp_clim}. Top block (global): time-mean 6-hour precipitation in mm at 25~km from ERA5 and from the three climate models after Stage~1. Bottom block (regional): the fields downscaled to 3~km over CONUS, with HRRR as reference. In each block, the rows are the control run, the $+4$~K run, and their difference. Color scales are shared across models within each block.}\label{fig:precip_clim}
\end{figure*}

Under control forcing, the Stage~1 output of all three climate models reproduces the ERA5 temperature climatology (Fig.~\ref{fig:temp_clim}, global block), including the equator-to-pole gradient, the land--sea contrast, and the cold anomalies over high terrain. The precipitation fields likewise contain the intertropical convergence zone, the mid-latitude storm tracks, and the monsoon regions (Fig.~\ref{fig:precip_clim}, global block), differing from ERA5 mainly over tropical land, where the CESM-driven field and, more so, the LUCIE-3D-driven field are wetter than ERA5 over the Amazon, central Africa, and South and Southeast Asia, whereas the ACE2-driven field is the closest to ERA5.

\begin{figure*}[tbp]
\centering
\includegraphics[width=0.9\textwidth]{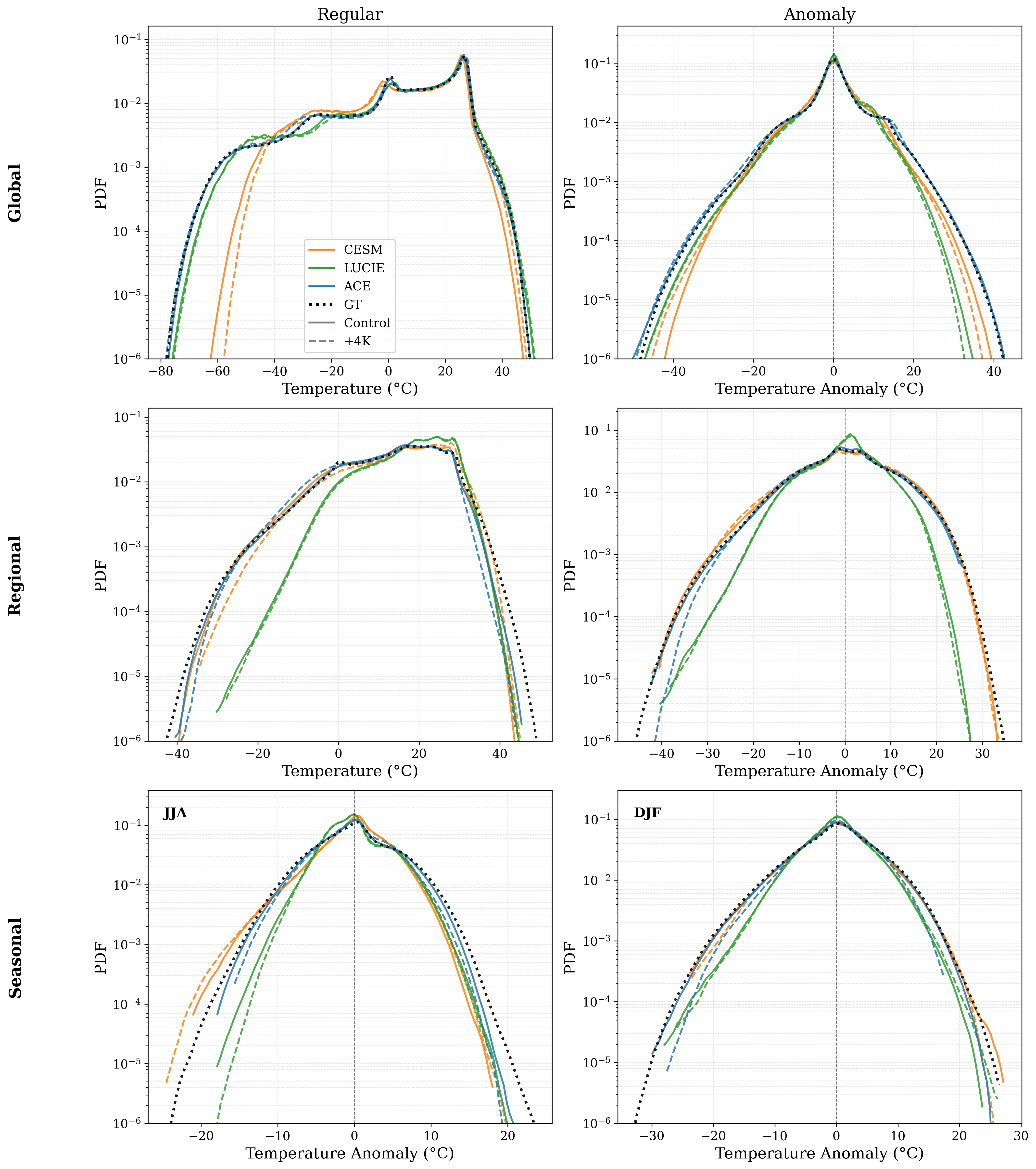}
\caption{\textbf{Probability density functions of downscaled temperature.} Rows: global (25~km, Stage~1), regional (3~km CONUS, Stage~2), and seasonal (regional anomalies for June--August, JJA, and December--February, DJF). Left column: temperature in \textdegree{}C. Right column: temperature anomaly in \textdegree{}C. Solid lines are the control runs and dashed lines the $+4$~K runs. The dotted black line (GT) is the reference, ERA5 in the global row and HRRR in the regional and seasonal rows.}\label{fig:temp_pdf}
\end{figure*}

The temperature densities follow ERA5 from about $-20$ to $30$\,\textdegree{}C and through the warm tail (Fig.~\ref{fig:temp_pdf}, top row), although the models differ in the cold tail, where the CESM-driven density ends near $-60$\,\textdegree{}C, whereas the ACE2- and LUCIE-3D-driven densities follow ERA5 to about $-80$\,\textdegree{}C. The anomaly densities agree with ERA5 in the bulk, but only the ACE2-driven density follows ERA5 over the full range of the tails, where the LUCIE-3D and CESM densities are narrower.

\begin{figure*}[tbp]
\centering
\includegraphics[width=0.9\textwidth]{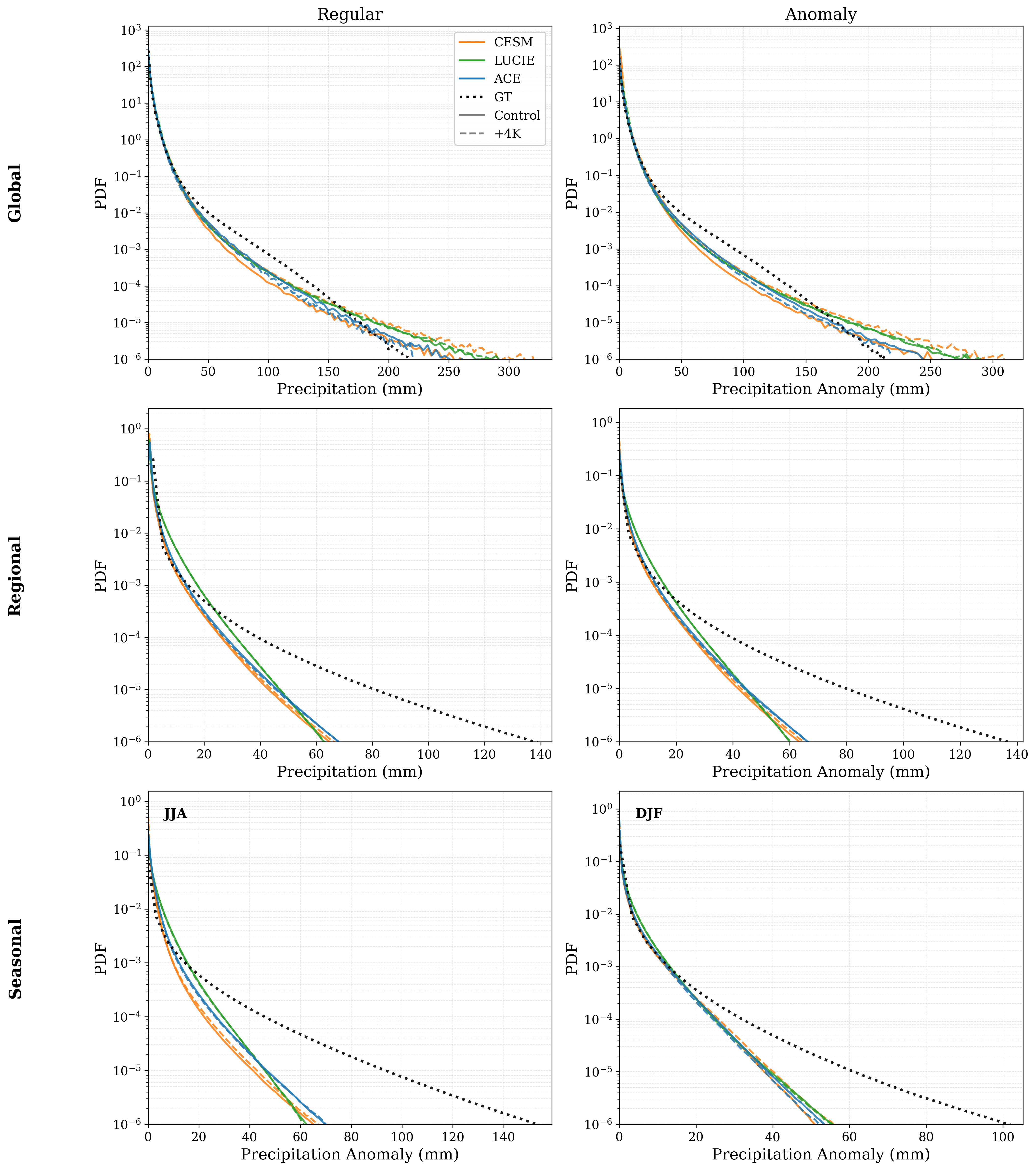}
\caption{\textbf{Probability density functions of downscaled precipitation.} Rows, line styles, and references as in Fig.~\ref{fig:temp_pdf}. Left column: 6-hour accumulation in mm. Right column: anomaly of the 6-hour accumulation in mm.}\label{fig:precip_pdf}
\end{figure*}

The precipitation densities follow ERA5 up to about 30~mm per 6~hours (Fig.~\ref{fig:precip_pdf}, top row). Between about 30 and 170~mm, all three lie below ERA5 (the CESM-driven density lowest), while beyond about 170~mm they lie above it. The ERA5 density ends near 220~mm, whereas the downscaled densities extend to 260~mm for ACE2, 290~mm for LUCIE-3D, and 320~mm for CESM. Stage~1 therefore underestimates the frequency of moderate-to-heavy accumulations and overestimates the far tail. For every model, the control and $+4$~K precipitation densities are nearly indistinguishable.

The models begin to separate in their response to $+4$~K (Figs.~\ref{fig:temp_clim} and~\ref{fig:precip_clim}, global blocks, difference rows). The CESM-driven temperature field warms the most, by about 2 to 4\,\textdegree{}C over continental interiors and high latitudes, whereas the LUCIE-3D-driven response is much weaker and nearly uniform. The ACE2-driven response is also weak but has regions of opposite sign, among them a cooling patch over North America. In precipitation, the CESM-driven response has the largest amplitude, with increases poleward of about 50\textdegree{} in both hemispheres and along the tropical Pacific convergence zones, and decreases over the subtropical Atlantic and Indian Oceans. The LUCIE-3D-driven response is the weakest, with a narrow increase along the intertropical convergence zone and a decrease in the subtropics to its south. The ACE2-driven response, in contrast, is comparable in amplitude to that of CESM and shares its high-latitude and equatorial Pacific increases and subtropical decreases, though over North America it forms a dipole that is wetter in the west and drier in the east.

\subsection{Regional downscaling at 3~km}\label{sec:res_regional}

Under control forcing, the 3~km temperature fields agree with each other and with HRRR (Fig.~\ref{fig:temp_clim}, regional block), as the warm southern tier, the cooler interior, and the cold Rocky Mountains and Appalachians are present in all three. The densities differ in width (Fig.~\ref{fig:temp_pdf}, middle row), where the LUCIE-3D-driven density is the narrowest and lacks part of both tails, the CESM-driven density is the broadest with a slight warm bias relative to HRRR, and the ACE2-driven density lies between them.

The CESM- and ACE2-driven precipitation fields reproduce the wet Pacific Northwest coast and the wet Gulf and Atlantic coasts of HRRR, though they are slightly drier than HRRR over the eastern interior (Fig.~\ref{fig:precip_clim}, regional block). The LUCIE-3D-driven field, in contrast, has a wet bias over the eastern two-thirds of CONUS, with a sharp boundary near 100\textdegree{}W. The same bias appears in the densities, where the LUCIE-3D-driven density lies above HRRR below about 20~mm (Fig.~\ref{fig:precip_pdf}, middle row). Beyond about 25~mm, all three densities lie below HRRR. The HRRR density extends to about 140~mm but the model densities only to about 60 to 70~mm, so the 3~km fields lack the largest local accumulations. This deficit is larger in summer than in winter (Fig.~\ref{fig:precip_pdf}, bottom row), as the HRRR anomaly density reaches about 150~mm in JJA and 100~mm in DJF while the model densities end near 60 to 70~mm in both seasons. As at 25~km, the control and $+4$~K densities overlap for every model.

Under the same $+4$~K forcing, the three climate models give different temperature responses over CONUS, two of them opposite in sign (Fig.~\ref{fig:temp_clim}, regional block, difference row). The CESM-driven field warms across the domain by about 2 to 4\,\textdegree{}C, most over the interior West. The LUCIE-3D-driven field changes little and has no organized pattern, whereas the ACE2-driven field cools over much of CONUS by about 2 to 3\,\textdegree{}C. While the sign of the ACE2 cooling over North America is faintly visible in the 25~km field, its extent across CONUS and its amplitude are established only at 3~km. In the absence of an observational reference for the $+4$~K scenario, the accuracy of these responses cannot be assessed directly, although the CESM response is the only one of the three that follows from the governing equations.

The precipitation responses differ in spatial pattern (Fig.~\ref{fig:precip_clim}, regional block, difference row). The CESM-driven field becomes wetter along a band from the southern Plains through the Midwest to the Northeast and drier over the interior West and the Southeast. The LUCIE-3D-driven field becomes wetter over the eastern third of CONUS and drier over the Southwest and central Plains, whereas the ACE2-driven field becomes wetter over the West and along the Gulf coast and drier over the northern Plains, the Midwest, and the Northeast. As a result, no two models agree on the sign of the mean precipitation change over the central and eastern United States. Note that these are changes in the time mean, whereas the flood hazard depends on extremes, which Section~\ref{sec:res_risk_flood} treats separately.

\subsection{Heat risk}\label{sec:res_risk_heat}

\begin{figure*}[tbp]
\centering
\textbf{(a) Heat}\\[2pt]
\includegraphics[width=0.55\textwidth]{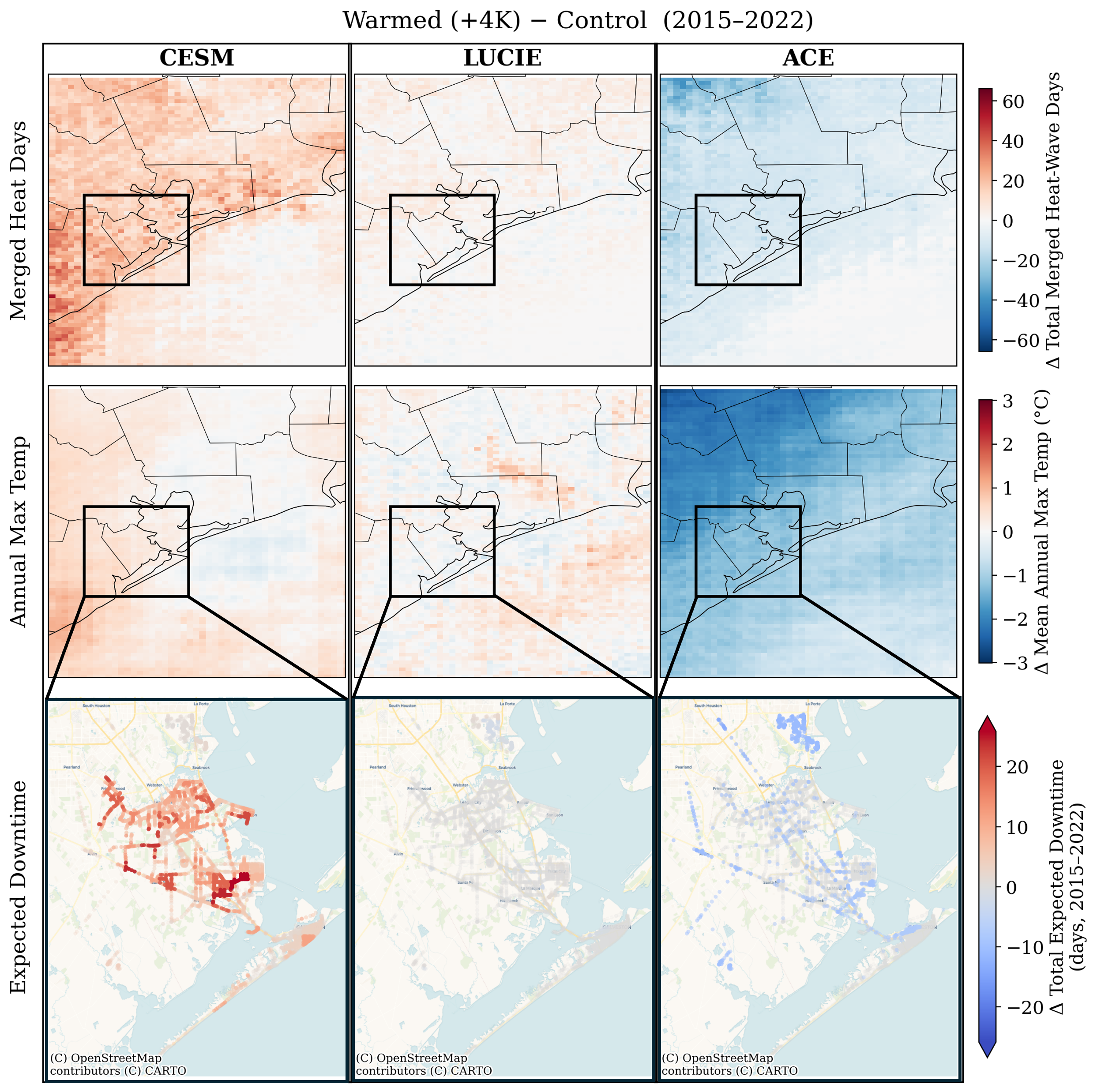}\\[6pt]
\textbf{(b) Flood}\\[2pt]
\includegraphics[width=0.55\textwidth]{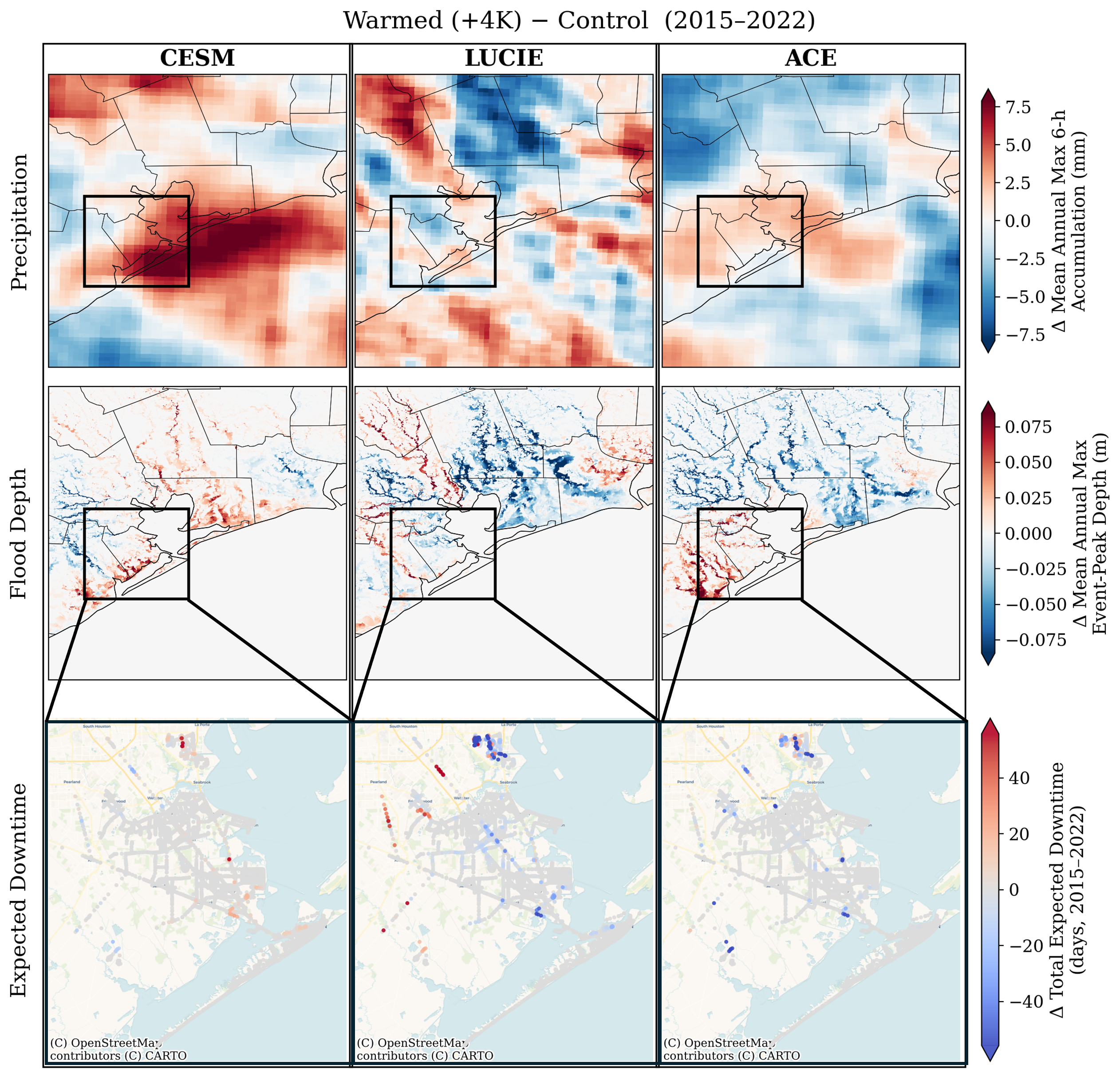}
\caption{\textbf{Change in hazard and in expected downtime under $+4$~K, 2015--2022.} All panels show $+4$~K minus control. Columns are CESM, LUCIE-3D (labeled LUCIE), and ACE2 (labeled ACE). \textbf{a}~Heat. Top row: change in the total number of merged heat-wave days above 35\,\textdegree{}C. Middle row: change in mean annual maximum temperature. Bottom row: change in total expected downtime per asset. \textbf{b}~Flood. Top row: change in mean annual maximum 6-hour precipitation. Middle row: change in mean annual maximum event-peak flood depth. Both are computed over all simulated windows without event selection. Bottom row: change in total expected downtime per road and railway asset. The black rectangle in the hazard rows marks the extent of the asset maps in the bottom rows.}\label{fig:diff_panel_both}
\end{figure*}

Both heat IMs follow the regional temperature response (Fig.~\ref{fig:diff_panel_both}a). Under $+4$~K, the number of merged heat-wave days over the eight years increases with CESM (most to the west of Galveston Bay), increases slightly with LUCIE-3D, and decreases by about 20 to 30 days with ACE2. Similarly, the mean annual maximum temperature rises by less than about 1\,\textdegree{}C with CESM, changes by a few tenths of a degree in either direction with LUCIE-3D, and falls by about 2 to 3\,\textdegree{}C with ACE2.

The eight-year cumulative damage probability of Eq.~\ref{eq:cumul_prob} is close to 1 for every model and both scenarios, changing by an amount of order $10^{-5}$ under $+4$~K. This is because the annual maximum temperature in Galveston County approaches or exceeds the DS1 median of 35\,\textdegree{}C for bridges and railways in most years, so nearly every bridge and railway asset is expected to reach DS1 at least once in eight years. This metric therefore does not separate the scenarios, whereas expected downtime and expected loss do.

\begin{figure*}[tbp]
\centering
{\setlength{\fboxsep}{4pt}\setlength{\fboxrule}{0.8pt}%
\textbf{(a) Heat}\\[2pt]
\fbox{\includegraphics[width=0.70\textwidth]{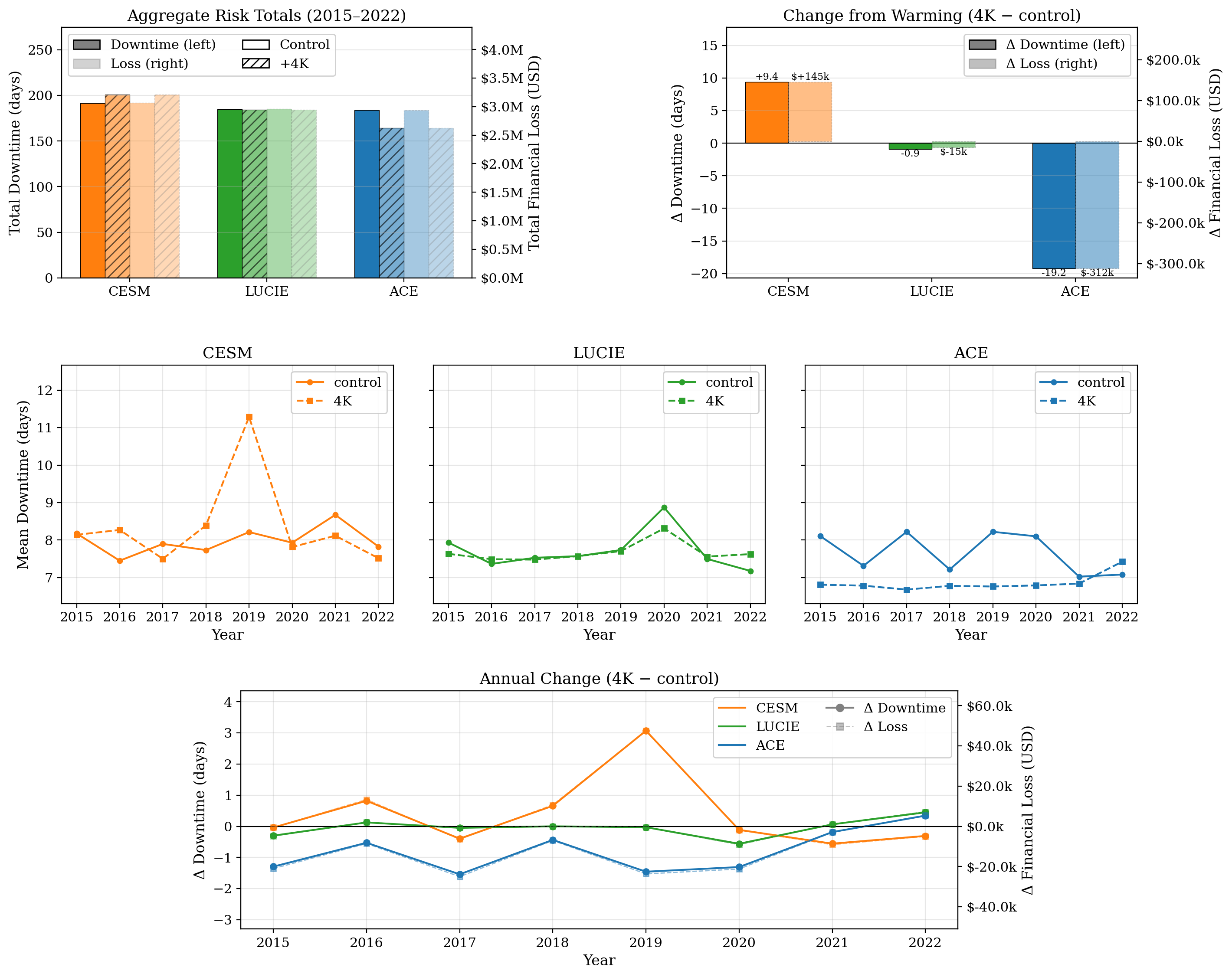}}\\[6pt]
\textbf{(b) Flood}\\[2pt]
\fbox{\includegraphics[width=0.70\textwidth]{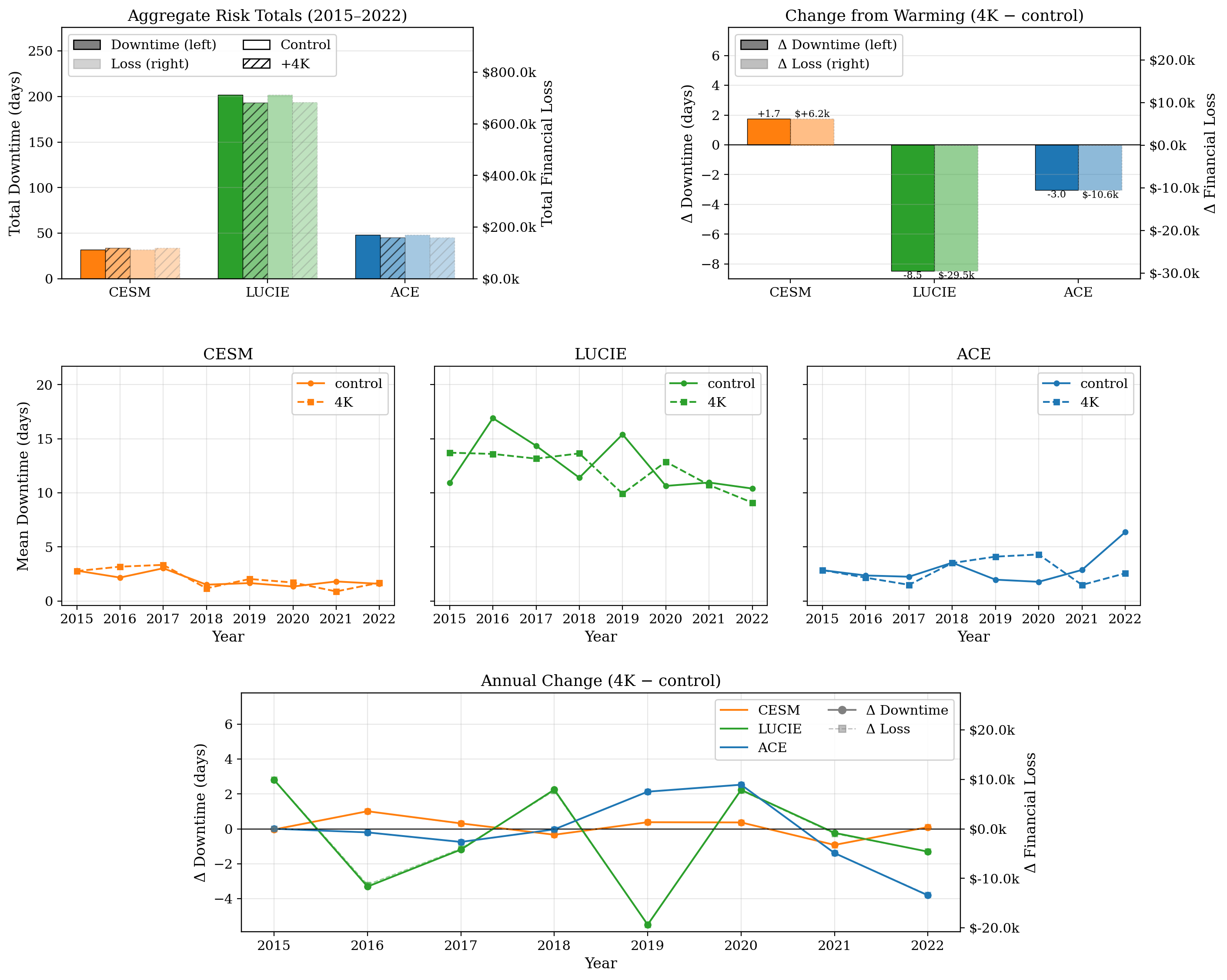}}%
}
\caption{\textbf{Expected downtime and financial loss, 2015--2022.} \textbf{a}~Heat. \textbf{b}~Flood. In each block, the upper row shows the eight-year aggregate expected downtime and financial loss for the control and $+4$~K runs (left) and their change under $+4$~K (right). The middle row shows the mean annual expected downtime for each model, control solid and $+4$~K dashed. The lower row shows the annual change in expected downtime and loss. LUCIE and ACE denote LUCIE-3D and ACE2. The loss axes differ between the hazards because the loss per damage state is \$100k to \$1M for heat and \$1k to \$50k for flood.}\label{fig:risk_consolidated_both}
\end{figure*}

Under control forcing, the aggregate expected downtime over the eight years is about 192~days with CESM, 185~days with LUCIE-3D, and 184~days with ACE2 (Fig.~\ref{fig:risk_consolidated_both}a). Bridges and railways account for almost all of it, because the road IM rarely approaches the road fragility medians at this coastal location. Under $+4$~K, however, the responses differ in sign, as expected downtime changes by $+9.4$~days and expected loss by $+\$145$k with CESM, by $-0.9$~days and $-\$15$k with LUCIE-3D, and by $-19.2$~days and $-\$312$k with ACE2. Roads account for 5.9~days of the CESM increase, in cells where the merged heat-wave length exceeds the DS1 median, but for none of the change with LUCIE-3D or ACE2. The assessed heat risk therefore increases where CESM warms, decreases where ACE2 cools, and stays nearly constant with LUCIE-3D. With ACE2, a warming scenario thus yields a lower assessed heat risk than the control.

The annual values show how these totals arise (Fig.~\ref{fig:risk_consolidated_both}a). The CESM $+4$~K downtime exceeds its control in three of the eight years, with the difference in 2019 accounting for most of the eight-year change, and the CESM difference changes sign from year to year. In contrast, the LUCIE-3D difference stays near zero, while the ACE2 difference is negative in every year except 2022.

The change is also organized in space (Fig.~\ref{fig:diff_panel_both}a, bottom row). With CESM, expected downtime increases across the road network, most in the south-east of the county where the increase exceeds 20~days per asset. With LUCIE-3D, it changes little, while with ACE2, it decreases by up to about 10~days per asset. Thus, three models with similar control climatologies and similar control risk give heat-risk responses of different sign to the same forcing.

\subsection{Flood risk}\label{sec:res_risk_flood}

The flood assessment covers road and railway assets and uses the event-peak depths of Section~\ref{sec:flood_im}. LUCIE-3D produces several times more wet events than the other two models (Supplementary Table~7). From control to $+4$~K, the count rises from 68 to 82 with CESM ($+20.6\%$) but falls from 399 to 391 with LUCIE-3D ($-2.0\%$) and from 114 to 92 with ACE2 ($-19.3\%$). Warming therefore increases the frequency of wet events only with CESM.

The change in mean annual maximum 6-hour precipitation has both signs within the domain for all three models (Fig.~\ref{fig:diff_panel_both}b, top row), while the change in annual maximum flood depth follows the drainage network and differs in sign across models (Fig.~\ref{fig:diff_panel_both}b, middle row). With CESM, the annual maxima deepen along the channels around Galveston Bay. With ACE2, they become shallower over most of the domain and deepen only to the south-west of the asset extent, whereas with LUCIE-3D, they deepen west of Houston and become shallower along the Trinity River and to its east. These depth changes do not follow the wet-event counts, because depth also depends on where the rain falls and how the runoff is routed.

Under control forcing, the aggregate expected downtime is 31.9~days with CESM, 202.0~days with LUCIE-3D, and 48.0~days with ACE2, with expected losses of \$112.7k, \$712.6k, and \$169.8k, respectively (Fig.~\ref{fig:risk_consolidated_both}b). The LUCIE-3D total is about six times the CESM total, in line with its larger number of wet events and its regional wet bias. Under $+4$~K, expected downtime and loss increase by 1.7~days and \$6.2k with CESM, but decrease by 8.5~days and \$29.5k with LUCIE-3D and by 3.0~days and \$10.6k with ACE2.

The annual differences change sign repeatedly for all three models (Fig.~\ref{fig:risk_consolidated_both}b, lower row). The CESM differences are small, whereas the LUCIE-3D differences are the largest, as its annual downtime is the highest and most variable of the three. With ACE2, the $+4$~K downtime is higher than the control in 2019 and 2020 and lower in 2021 and 2022. The eight-year changes are thus the residual of annual changes of both signs rather than a persistent offset between the two scenarios.

At the asset level, the change in expected downtime is confined to a small number of road and railway assets (Fig.~\ref{fig:diff_panel_both}b, bottom row), where the changes are mostly positive with CESM, of both signs with LUCIE-3D, and weaker and of both signs with ACE2, with decreases at many of the affected assets. As for heat, the same forcing gives flood-risk responses of different sign. Unlike heat, however, the control-scenario flood risk already differs widely between models, even though the control precipitation fields of Section~\ref{sec:res_regional} share the large-scale pattern of HRRR.

\section{Discussion}\label{sec:discussion}

Our results show that validating each component of a climate risk pipeline separately is not sufficient to establish the reliability of the resulting risk estimate. Each component of the pipeline passes the evaluation normally applied to it. Under control forcing, the downscaled temperature climatologies of the three climate models agree with ERA5 at 25~km and with HRRR at 3~km, and the heat-risk totals differ by about 4\%. Yet the same three pipelines give regional responses to $+4$~K forcing that differ in sign. The change in expected heat-related downtime ranges from $+9.4$~days with CESM to $-19.2$~days with ACE2, and that in flood-related downtime from $+1.7$~days with CESM to $-8.5$~days with LUCIE-3D. In both cases, the range across models is larger than the change in any single model. Agreement of each component with its reference therefore does not establish agreement at the asset.

The divergence originates in part from the fact that the regional response is not contained in the global one. The LUCIE-3D and ACE2 temperature responses are weak at 25~km, and only at 3~km does the ACE2 response emerge as a cooling across CONUS with a definite amplitude. The risk model then amplifies the divergence, because a fragility curve is a threshold function of the hazard, so that a difference in the hazard near the threshold changes the risk by a larger factor than it changes the climatology. In the heat assessment, for example, roads contribute to the change in downtime only with CESM, in the cells where the merged heat-wave length exceeds the DS1 median. In the flood assessment, the wet-event rule is the same for all models, yet the control-scenario flood downtime with LUCIE-3D is about six times that with CESM because the downscaled LUCIE-3D precipitation has a wet bias over the eastern United States. For a precipitation-driven hazard, the climate model thus changes the baseline risk as well as the response to warming.

An evaluation made at any single stage would not have revealed these outcomes, because the control climatologies do not show the difference in forced response, the 25~km response does not show the 3~km response, and the precipitation climatology does not show the factor of six in flood downtime. A regional risk estimate therefore requires the full pipeline to be run and evaluated for each climate model, on the asset-level quantity itself, and the estimate has to be reported together with the model that produced it. Exchanging one emulator for another is not a neutral implementation choice, since it can reverse the sign of the assessed impact.

We emphasize that these experiments do not show which response is correct, as no observation exists for a $+4$~K world. The emulators are trained on the historical record, and nothing in their training constrains their response to forcing outside it. CESM is the only one of the three whose response follows from the governing equations, which makes it the natural reference for the emulators. However, it is also a single model, with a parameterized response of its own, and its regional response is unverified here. Moreover, the CESM and emulator experiments differ in their SST forcing (a repeating climatology in CESM, interannually varying SST in the emulators), so a year-by-year comparison between them is not like for like.

This sensitivity raises the question of whether such a pipeline could be used for control, for example to choose a mitigation action that brings regional heat risk to a target level. At present, it could not, because the risk metric changes sign with the climate model and so would the recommended action. The problem would become well posed if the model choice were treated as a quantified uncertainty, through an ensemble of emulators or through calibration of the regional response against observations, a formulation we leave to future work.

The absolute risk values reported here should be interpreted with caution. The multi-year accumulation has no memory, since each year starts from a restored asset, so progressive degradation is not tracked and the cumulative damage probability saturates near 1. The fragility parameters are representative of an asset class and do not depend on the age, condition, or microclimate of the asset. Replacing them with higher-fidelity models would change the absolute risk values. We expect the comparison across climate models to be less affected, because the same parameters are applied to all of them, though we have not tested this. In the flood model, each 6-hour window is an independent steady state, so the growth, recession, and persistence of a flood are not represented, and because river inflow and coastal water levels are excluded, only pluvial flooding is assessed. Flood depth is sampled at the asset centroid from a cell of about 300~m, bridges are excluded, and the wet-event thresholds and the 24-hour dry gap are fixed choices. The 3~km precipitation lacks the largest accumulations found in HRRR, so flood depths are likely underestimated for all models. The assessment also covers one county and eight years per run, with a single realization of each experiment, so internal variability is not separated from the forced response, and the divergence between models may differ in regions where the hazard lies on a steeper part of the fragility curves.

\section{Conclusions}\label{sec13}

DeepRisk projects the output of a climate model through two stages of deep learning downscaling onto heat and flood risk estimates for individual transportation assets. Because the downscaling and risk models are fixed, the framework isolates the effect of the climate model on the risk estimate. Applied to a physics-based GCM and two AI emulators, it shows that pipelines whose components each agree with their reference under control forcing can still disagree in the sign of the regional response to ocean warming, a disagreement that passes directly into expected downtime and loss.

The disagreement arises because the regional response of a climate model is not determined by its response at coarse resolution, and because the response of an emulator to forcing outside its training record is not constrained by physical laws. The fragility curve, a threshold function, then turns a modest difference in the hazard into a large difference in risk. These mechanisms do not depend on the study region, whereas the specific risk values do not transfer, since they depend on screening-level fragility and consequence parameters, a memoryless accumulation, a pluvial-only flood model, and a single county.

Asset-level risk under a changing climate, the problem posed at the outset, can now be computed quickly with AI emulators and learned downscaling. That speed, however, does not remove the need for evaluation, and evaluating each component separately is not sufficient. A climate risk pipeline is only as reliable as its end-to-end behavior, and it should therefore be evaluated on the asset-level quantity it delivers, with several climate models, a physics-based GCM as reference, and the spread across models reported alongside the estimate.

\backmatter

\bmhead{Data availability}

All input data are public. ERA5 \citep{hersbach2020era5} and HRRR \citep{dowell2022hrrr} were used for training and validation. The control and $+4$~K runs of CESM~2.1.5 \citep{danabasoglu2020cesm2}, LUCIE-3D \citep{lucie_ref}, and ACE2 \citep{ace2_ref} are the coarse inputs. The repository README at \url{https://github.com/moeindarman77/deeprisk} gives the access point for each dataset and model release and the steps to regenerate the climate model runs and the downscaled fields. The trained model checkpoints are archived on Zenodo at \url{https://doi.org/10.5281/zenodo.23826062}.

\bmhead{Code availability}

The two-stage downscaling pipeline, the Stage~1 training code (the \texttt{arrgen} package of \citet{guan2026downscaling}), the Stage~2 training script, the CESM post-processing scripts, the inference notebooks, and the conda environment specification are available under the MIT license at \url{https://github.com/moeindarman77/deeprisk}. The repository includes ten-timestep samples of each coarse input so that the inference notebooks run without the full datasets.

\bmhead{Acknowledgements}

This work is part of the activities of the Center for Catastrophe Modeling and Resilience at Lehigh University (www.catmodeling.org). Part of this work was carried out at Fujitsu Research of America during the internships of M.D. and Se.M.
Computational resources were provided by NCAR CISL (allocation UCSC0009), NSF ACCESS (allocation MTH260017), and the National Energy Research Scientific Computing Center (NERSC), a Department of Energy Office of Science User Facility supported by the Office of Science of the U.S. Department of Energy under Contract No.~DE-AC02-05CH11231, using NERSC award DDR-ERCAP0038781.

\bmhead{Funding}

M.D. and A.C. were supported by the National Science Foundation (grant no.~2425667). A.C. acknowledges support from the Sloan Research Fellowship and Schmidt Sciences, LLC. Se.M. and Su.M. were supported by Lehigh University through the ``Research Futures: Major Program Development'' and ``Research Futures: Special Seed Funding Opportunity'' grants.

\bmhead{Author contributions}

Se.M. denotes Sena Mursel and Su.M. denotes Sushreyo Misra. M.D. ran the climate model experiments, developed the deep learning models, and performed the downscaling. Se.M. performed the heat risk analysis. R.V. performed the flood simulations and the flood risk analysis. S.H., H.Y.W., Su.M., and A.C. supervised the research. All authors analyzed the results, wrote the manuscript, and read and approved the final version.

\bmhead{AI declaration}

Claude Fable 5.2 (Anthropic) was used to assist with writing and editing the text, with developing code, and with preparing figure layouts. All figures are plotted from the model outputs by code that the authors reviewed. The authors reviewed and verified all text, code, references, and results, and take full responsibility for the content of the paper.

\bmhead{Competing interests}

The authors declare no competing interests.

\bibliography{sn-bibliography}

\clearpage
\setcounter{table}{0}
\setcounter{figure}{0}
\setcounter{equation}{0}
\renewcommand{\thetable}{Supplementary Table~\arabic{table}}
\renewcommand{\thefigure}{Supplementary Figure~\arabic{figure}}
\renewcommand{\theequation}{S\arabic{equation}}
\makeatletter
\@ifundefined{theHtable}{}{\renewcommand{\theHtable}{S\arabic{table}}}
\@ifundefined{theHfigure}{}{\renewcommand{\theHfigure}{S\arabic{figure}}}
\@ifundefined{theHequation}{}{\renewcommand{\theHequation}{S\arabic{equation}}}
\makeatother

\begin{center}
{\Large\bfseries Supplementary Information}
\end{center}

\suppnote{Reference datasets}\label{note:datasets}
The fifth-generation reanalysis of the European Centre for Medium-Range Weather Forecasts (ERA5) provides global atmospheric fields \citep{hersbach2020era5}, which we use every 6~hours on a regular 0.25\textdegree{} latitude--longitude grid of 720$\times$1440 points (about 25~km). From ERA5 we use 2-meter temperature, specific humidity at model level~133, the eastward and northward wind components at model level~83, and 6-hour accumulated total precipitation, with the surface geopotential as a static conditioning variable. ERA5 is the training target of the Stage~1 diffusion model and the source of its per-channel normalization statistics (\ref{tab:edm_stats}). It also provides the initial conditions of the climate model experiments and the 25~km reference against which the Stage~1 output is validated.

The High-Resolution Rapid Refresh (HRRR) is a convection-permitting numerical weather prediction system operated by the National Oceanic and Atmospheric Administration, with a horizontal resolution of about 3~km over the contiguous United States (CONUS) \citep{dowell2022hrrr}. The fields used here are on a Lambert conformal grid of 960$\times$1560 points. From HRRR we use 2-meter temperature and accumulated precipitation, with the terrain elevation as a static conditioning input. HRRR is the training target of the Stage~2 model, the source of its output denormalization statistics (\ref{tab:l2_stats}), and the 3~km reference against which the Stage~2 output is validated. \ref{tab:datasets} summarizes both datasets.

\suppnote{Climate model configurations}\label{note:models}
The grids, vertical levels, and output variables given here are those used in this study, although each model can be run at other resolutions or with more vertical levels (\ref{tab:models}).

\paragraph{CESM.}
The Community Earth System Model (CESM), version 2.1.5 \citep{danabasoglu2020cesm2}, is a physics-based general circulation model. We run it with an active atmosphere and land and with prescribed sea surface temperature (SST) and sea-ice concentration, following the protocol of the Atmospheric Model Intercomparison Project (AMIP). The atmosphere is the Community Atmosphere Model version~6 and the land model is the Community Land Model version~5 with biogeochemistry and prognostic crops, both on a finite-volume 0.9\textdegree$\times$1.25\textdegree{} grid (192$\times$288, about 100~km). The ocean is a data component that reads SST from a boundary file, while greenhouse gases and aerosols follow the SSP3-7.0 scenario of the Coupled Model Intercomparison Project Phase~6. The source code was not modified. With a 30-minute physics timestep and a 365-day calendar, the model outputs instantaneous temperature, specific humidity, horizontal winds, and surface pressure every 6~hours, together with the total precipitation rate. Before downscaling, the fields on hybrid levels are interpolated linearly in the logarithm of pressure to surfaces of constant $\sigma$ (the ratio of pressure to surface pressure). Temperature and humidity are taken at $\sigma = 0.95$ and winds at $\sigma = 0.34$, which are the two levels used by the downscaling pipeline.

\paragraph{LUCIE-3D.}
LUCIE-3D is an artificial intelligence (AI) climate emulator built on the Spherical Fourier Neural Operator (SFNO) architecture \citep{lucie_ref}. Here, it runs on a 48$\times$96 Gaussian grid at T30 spectral truncation (about 300~km, 3.75\textdegree{}) with 8 vertical $\sigma$-levels and predicts temperature, specific humidity, wind components, surface pressure, and precipitation every 6~hours, with SST prescribed as in the AMIP protocol.

\paragraph{ACE2.}
ACE2 is an AI climate emulator with 450~million parameters, also built on the SFNO architecture \citep{ace2_ref}. It runs on a 180$\times$360 Gaussian grid (about 100~km, 1\textdegree{}) with 8 vertical layers and predicts its prognostic and diagnostic variables every 6~hours.

Both emulators were trained on ERA5 (ACE2 at about 100~km resolution) and run at a fraction of the computational cost of physics-based models.

\suppnote{SST perturbation implementation}\label{note:sst}
The $+4$~K SST perturbation described in the Methods of the main text is applied differently in the two emulators and in CESM, because the models read their boundary conditions in different forms.

\paragraph{AI emulators.}
For LUCIE-3D and ACE2, the $+4$~K anomaly is added to the SST field of the ERA5-derived forcing files at ocean grid points, which are identified with a land--sea mask. To avoid a discontinuity at the coast, the perturbed ocean values are blended into coastal land by Gaussian smoothing with a standard deviation of 1.7~grid cells, out to a maximum distance of 20~grid cells from the coast. The control forcing passes through the same procedure with an anomaly of 0~K, so that the control and $+4$~K forcings differ only in the anomaly. Both emulators are initialized from ERA5 on 1~January~2015 and are forced with SST that varies from year to year over the simulation period.

\paragraph{CESM.}
The CESM data-ocean component reads a repeating monthly climatology of SST and sea ice, the standard HadOIBl boundary product. In the $+4$~K run, 4.0~K is added to the climatological SST at every ocean point and in every month, while the prescribed sea-ice concentration is left unchanged. Because the SST annual cycle repeats, the eight simulated years are eight realizations of the same SST forcing that differ only through internal variability of the atmosphere, unlike the emulator experiments, whose SST varies from year to year. The CESM runs are standard startup integrations that begin on 1~January~2015.

\suppnote{Stage~1 (EDM) architecture, transforms, and sampler}\label{note:edm}
Stage~1 is the pretrained diffusion model described in the Methods of the
main text, which follows the EDM formulation of \citet{karras2022edm}.

\paragraph{Architecture.}
The network is a U-Net for super-resolution with an inner channel dimension of 32, channel multipliers [1, 2, 4, 8, 16], and 3~residual blocks per resolution level, with group normalization (32~groups) in every block. Padding is circular in longitude and replicated in latitude, which makes the convolutions periodic in longitude. The network takes 6~input channels (the 5~target variables and the surface geopotential) and returns 5~output channels at 720$\times$1440.

\paragraph{Preprocessing.}
The climate model output is transformed before it is passed to the diffusion model. Precipitation is transformed logarithmically to reduce the weight of its upper tail,
\begin{equation}\label{eq:log_precip}
    P_{\text{transformed}} = \log\!\left(\frac{P}{1.1 \times 10^{-4}} + 1\right) + 0.17,
\end{equation}
where $P$ is the 6-hour accumulated precipitation in meters. All five
channels are then standardized to zero mean and unit variance,
\begin{equation}\label{eq:zscore}
    z = \frac{x - \mu}{\sigma},
\end{equation}
where $x$ is the channel value and $\mu$ and $\sigma$ are the ERA5
climatological mean and standard deviation of that channel
(\ref{tab:edm_stats}). In Eq.~\ref{eq:zscore} and in
\ref{tab:edm_stats} and \ref{tab:l2_stats}, $\sigma$ is a standard
deviation and not the vertical coordinate of Supplementary
Note~\ref{note:models}.

\begin{table}[h]
\centering
\caption{Normalization statistics of the five Stage~1 input channels,
computed from ERA5. The precipitation statistics are those of the
log-transformed variable of Eq.~\ref{eq:log_precip}.}\label{tab:edm_stats}
\begin{tabular}{llrr}
\hline
\textbf{Channel} & \textbf{Variable} & \textbf{Mean ($\mu$)} & \textbf{Std ($\sigma$)} \\
\hline
0 & 2-meter temperature (K) & 278.44 & 21.30 \\
1 & Specific humidity (kg\,kg$^{-1}$) & $6.97 \times 10^{-3}$ & $5.88 \times 10^{-3}$ \\
2 & Eastward wind (m\,s$^{-1}$) & 12.00 & 17.25 \\
3 & Northward wind (m\,s$^{-1}$) & $-0.026$ & 13.39 \\
4 & Precipitation (log-transformed) & 1.097 & 1.131 \\
\hline
\end{tabular}
\end{table}

\paragraph{Posterior sampling.}
At inference, the diffusion model generates the 25~km field conditioned on the coarse climate model input by posterior sampling. The reverse process runs for $N=35$ steps along the noise schedule of \citet{karras2022edm},
\begin{equation}\label{eq:sigma_schedule_si}
    t_i = \left(\sigma_{\max}^{1/\rho} + \frac{i}{N-1}\left(\sigma_{\min}^{1/\rho} - \sigma_{\max}^{1/\rho}\right)\right)^{\!\rho}, \quad i = 0, 1, \ldots, N-1,
\end{equation}
where $t_i$ is the noise level at step $i$, $\sigma_{\max}$ and $\sigma_{\min}$ are the largest and smallest noise levels, and $\rho$ sets the spacing of the steps (\ref{tab:edm_sampler}). At each step with noise level in the interval $[S_{\min},S_{\max}]=[0.01,20]$, noise is added with churn strength $S_{\text{churn}}=200$ and magnitude $S_{\text{noise}}=1$. The measurement model is a bilinear downsampling operator that maps the 25~km estimate to the resolution of the coarse input, and at each step the gradient of the mismatch between the downsampled estimate and the coarse input corrects the estimate toward consistency with that input. The surface geopotential is given as a conditioning channel at every step.

\begin{table}[h]
\centering
\caption{Constants of the Stage~1 posterior sampler and of the noise
schedule of Eq.~\ref{eq:sigma_schedule_si}.}\label{tab:edm_sampler}
\begin{tabular}{ll}
\hline
\textbf{Parameter} & \textbf{Value} \\
\hline
Reverse steps $N$              & 35 \\
$\sigma_{\min}$                & 0.001 \\
$\sigma_{\max}$                & 200 \\
$\rho$                         & 7 \\
Churn $S_{\text{churn}}$       & 200 \\
Churn interval $[S_{\min}, S_{\max}]$ & $[0.01, 20]$ \\
Noise $S_{\text{noise}}$       & 1 \\
Measurement operator           & bilinear downsampling (antialias) \\
\hline
\end{tabular}
\end{table}

\paragraph{Postprocessing.}
The network output is returned to physical units by inverting
Eq.~\ref{eq:zscore} and then, for precipitation, inverting
Eq.~\ref{eq:log_precip},
\begin{equation}\label{eq:inv_log_precip}
    P = \left(\exp\!\left(P_{\text{transformed}} - 0.17\right) - 1\right) \times 1.1 \times 10^{-4}.
\end{equation}

\suppnote{Stage~2 (Transformer) architecture and output denormalization}\label{note:l2}

\paragraph{Architecture.}
The Stage~2 model is a U-Net encoder--decoder with a Transformer bottleneck. The encoder has three downsampling blocks with channel progression 128$\to$256$\to$512$\to$512, each consisting of two 3$\times$3 convolutional layers with batch normalization and ReLU activation followed by a stride-2 convolution with a 4$\times$4 kernel that halves the spatial dimensions. The feature maps at the bottleneck are flattened into a sequence of spatial tokens and passed through a Transformer encoder with 4~layers, 8~attention heads, and a feedforward dimension of 2048. The decoder has three upsampling blocks with channel progression 512$\to$512$\to$256$\to$128, which upsample with transposed convolutions and concatenate the feature maps of the corresponding encoder level along the channel dimension. A final 1$\times$1 convolution maps the decoder output to the 2~output channels (temperature and precipitation).

\paragraph{Output denormalization.}
The model input is standardized with ERA5 statistics, whereas the model output is denormalized with HRRR statistics (\ref{tab:l2_stats}). The output is therefore on the scale of HRRR, the Stage~2 training target, rather than on the scale of ERA5, on which Stage~1 was trained. Because the HRRR precipitation statistics are in millimeters (kg\,m$^{-2}$) of 6-hour accumulation while the Stage~1 precipitation is in meters, the 3~km precipitation is in millimeters, which is the unit used in the main text.

\begin{table}[h]
\centering
\caption{CONUS crop and normalization statistics of Stage~2. Input
statistics are computed from ERA5 (temperature in K, precipitation in m).
Output statistics are computed from HRRR (temperature in K, precipitation
in mm, equivalent to kg\,m$^{-2}$, of 6-hour accumulation).}\label{tab:l2_stats}
\begin{tabular}{lll}
\hline
\textbf{Quantity} & \textbf{Value} & \textbf{Notes} \\
\hline
CONUS crop (latitude indices)  & [164, 260) & from the 720$\times$1440 global grid \\
CONUS crop (longitude indices) & [940, 1172) & yields 96$\times$232 at 25~km \\
Upsampling                     & bicubic to 960$\times$1560 & \texttt{align\_corners=True} \\
Input temperature $\mu,\sigma$ (K)      & 287.66,\ 11.32 & ERA5 \\
Input precipitation $\mu,\sigma$ (m)    & $2.01\times10^{-4},\ 1.12\times10^{-3}$ & ERA5 \\
Output temperature $\mu,\sigma$ (K)     & 287.03,\ 11.77 & HRRR \\
Output precipitation $\mu,\sigma$ (mm)  & 0.606,\ 3.589 & HRRR (kg\,m$^{-2}$, 6-h) \\
\hline
\end{tabular}
\end{table}

\begin{figure}[h]
\centering
\includegraphics[width=\textwidth]{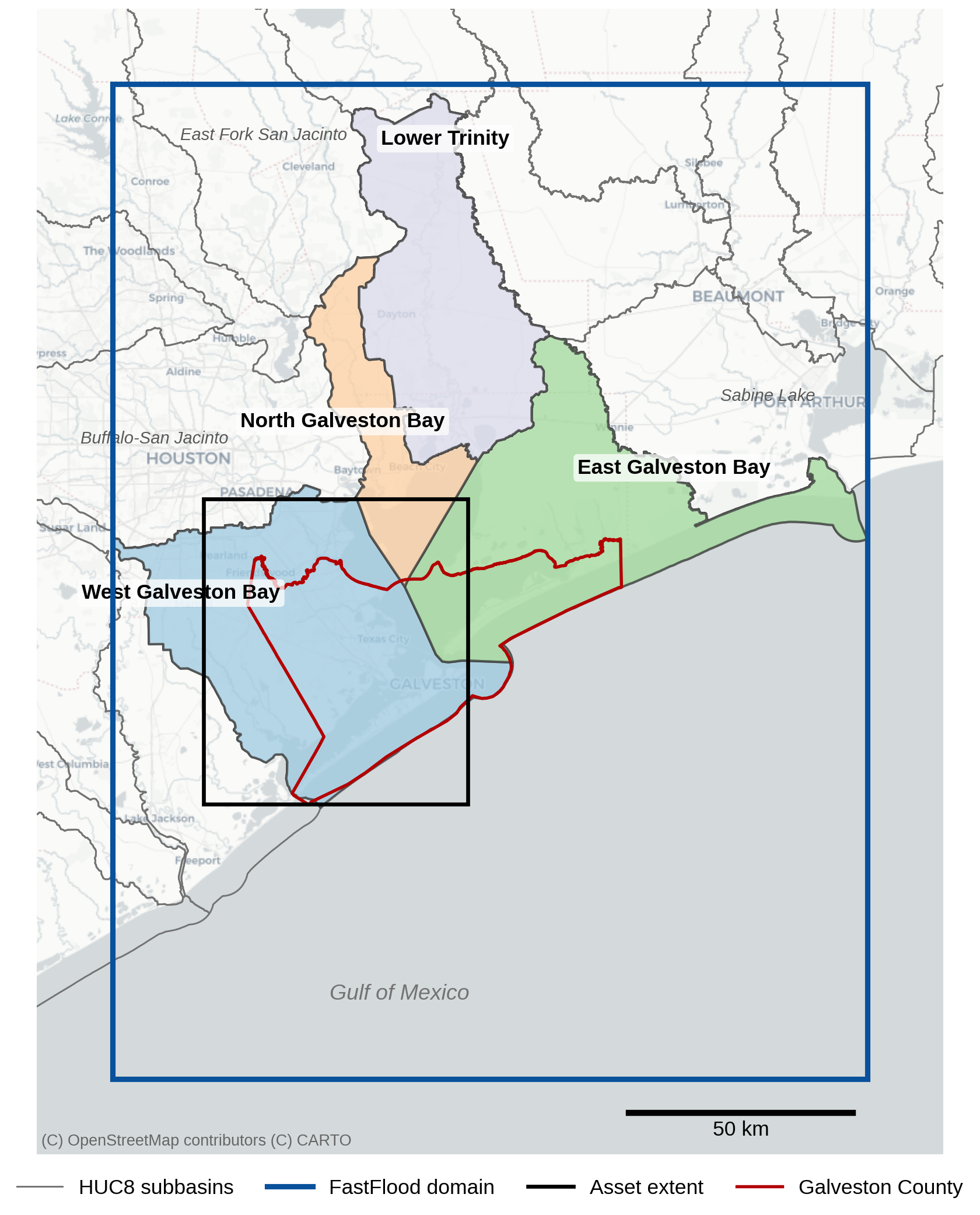}
\caption{Flood model domain and hydrologic coverage. The FastFlood domain (blue) contains in full the four HUC8 subbasins that drain directly to the Galveston Bay shoreline (shaded and labeled). Neighboring HUC8 subbasins are outlined in gray. The black rectangle marks the extent of the assessed road and railway assets, which lie within Galveston County (red).}\label{fig:flood_domain}
\end{figure}

\suppnote{Flood model domain and hydrologic coverage}\label{note:flood_domain}
The FastFlood domain is defined from watershed boundaries rather than as a box around Galveston County. It is a Web Mercator (EPSG:3857) rectangle that contains in full the four subbasins of the Watershed Boundary Dataset at Hydrologic Unit Code level~8 (HUC8) that drain directly to the Galveston Bay shoreline, i.e., the West Galveston Bay, East Galveston Bay, North Galveston Bay, and Lower Trinity subbasins (\ref{fig:flood_domain}). Galveston County, which holds every assessed asset, lies within the West Galveston Bay subbasin (85.6\% of the county area) and the East Galveston Bay subbasin (14.4\%), and all 5{,}463 road segments and 1{,}200 railway segments of the flood assessment are inside the domain.

Other subbasins that drain to Galveston Bay, among them the San Jacinto subbasins, are only partly inside the domain. Their water, however, enters the bay and does not flow overland onto the assets, so runoff generated outside the domain can affect an asset only through the water level of the bay, a coastal process that is not part of the rainfall-driven simulation.

Every asset drains a small local catchment. Sampled at each asset centroid, the FastFlood drainage-area raster gives a median upstream area of 0.19~km$^2$ for roads and 0.28~km$^2$ for railways, with the 90th percentile below 7~km$^2$ and no asset exceeding 300~km$^2$. No asset lies on the Brazos, Trinity, or San Jacinto rivers, whose drainage areas inside the domain reach 5{,}228~km$^2$ and whose catchments extend beyond it. The surface runoff that reaches the assets is therefore generated inside the simulated area (see Supplementary Note~\ref{note:fastflood} for a test with river inflow at the domain boundary).

\suppnote{FastFlood configuration}\label{note:fastflood}
The rain-on-grid simulations of the flood risk model use FastFlood v0.3.5 \citep{van2023breakthrough} with the same configuration for all six runs (\ref{tab:fastflood_config}).

\paragraph{Grid and terrain.}
The model grid is a Web Mercator (EPSG:3857) raster of 635 columns by 836 rows with a cell size of 305.7~m, which corresponds to about 266~m on the ground at the latitude of the domain. It spans 95.545\textdegree{} to 93.801\textdegree{}\,W and 28.508\textdegree{} to 30.506\textdegree{}\,N (Supplementary Note~\ref{note:flood_domain}). The terrain is the Copernicus GLO-30 digital elevation model (DEM) resampled to the model grid, with open water treated as an ocean boundary at mean sea level. Because the coastal plain is nearly flat, the flat-terrain correction of FastFlood is enabled, which prevents water on cells of near-zero slope from being routed along gradients that arise from numerical error.

\paragraph{Surface parameters.}
Manning roughness coefficients and saturated infiltration rates vary in space and are assigned by land-cover class from the land-cover and infiltration datasets that FastFlood retrieves for the domain.

\paragraph{Sub-grid channels.}
Channels narrower than a grid cell follow the bankfull hydraulic-geometry relations of \citet{bieger2015} for the Atlantic Plain physiographic division, which contains the Texas Gulf Coastal Plain. Channel width is $2.22\,A^{0.363}$~m and bankfull depth is $0.24\,A^{0.323}$~m, where $A$ is the upstream drainage area in km$^2$, computed for each cell from the DEM. These relations, which are fitted to 61 sites in the division, give channels up to about 50~m wide and 3.8~m deep within the domain.

\paragraph{Antecedent soil moisture.}
Antecedent soil moisture is the climatological median, for each calendar month, of relative surface saturation in the NASA POWER surface soil wetness product (MERRA-2 \texttt{GWETTOP}), computed from the 1991--2020 normals averaged over the domain. The value for the month of each window is applied uniformly in space. From January to December, the monthly values are 0.850, 0.860, 0.840, 0.750, 0.685, 0.685, 0.685, 0.640, 0.690, 0.695, 0.755, and 0.805.

\paragraph{Forcing and solver.}
Each 6-hour window is simulated independently, with rainfall from the 3~km precipitation field applied at a constant rate over the window. FastFlood uses a compensated steady-state method, which estimates the peak flood depth and flow velocity for a given rainfall intensity and duration rather than resolving the evolution of inundation in time. Its low cost makes it feasible to simulate the several thousand windows of each run. Windows whose domain-maximum rain rate is below 0.1~mm\,h$^{-1}$ are not simulated and are assigned zero flood depth. In a check of windows below this rate, the maximum depth was 8~cm and no cell was deeper than 0.1~m.

\paragraph{River inflow.}
Inflow from the Brazos, Trinity, and San Jacinto rivers at the domain boundary is not included in the configuration used for the results, although we also tested a configuration with boundary river inflow.
This test gave no appreciable change in flood depth at the asset locations, as expected given that no assessed asset is adjacent to a river channel (Supplementary Note~\ref{note:flood_domain}).

\paragraph{Outputs.}
Each simulation produces rasters of estimated peak flood depth (m) and flow velocity (m\,s$^{-1}$) over the domain, of which only the depth rasters are used in the risk assessment.

\begin{table}[h]
\centering
\caption{FastFlood configuration used for all flood simulations. $A$ is the upstream drainage area in km$^2$, $w$ the channel width, and $d$ the bankfull depth.}\label{tab:fastflood_config}
\begin{tabular}{lp{8.5cm}}
\hline
\textbf{Setting} & \textbf{Value} \\
\hline
Model build           & FastFlood v0.3.5 \\
Grid                  & EPSG:3857, 635 columns by 836 rows, 305.7~m cells (about 266~m on the ground) \\
Extent                & $95.545$--$93.801\textdegree{}$\,W, $28.508$--$30.506\textdegree{}$\,N \\
Terrain               & Copernicus GLO-30 DEM resampled to the grid, flat-terrain correction on \\
Roughness, infiltration & Spatially varying, by land-cover class \\
Sub-grid channels     & Bieger et al.\ (2015) Atlantic Plain, $w = 2.22\,A^{0.363}$~m, $d = 0.24\,A^{0.323}$~m \\
Soil moisture         & Monthly median relative saturation, NASA POWER \texttt{GWETTOP} 1991--2020 \\
Forcing               & Rain-on-grid, constant rate over each 6-hour window \\
Solver                & Compensated steady state, peak depth and velocity per window \\
Simulated windows     & Domain-maximum rain rate $\ge 0.1$~mm\,h$^{-1}$ \\
River inflow          & Not included (tested, Supplementary Note~7) \\
Ocean boundary        & Open water at mean sea level \\
\hline
\end{tabular}
\end{table}

\suppnote{Summary tables and wet-event counts}\label{note:moved_tables}
\ref{tab:datasets} summarizes the reference datasets of Supplementary Note~\ref{note:datasets} and \ref{tab:models} the climate model configurations of Supplementary Note~\ref{note:models}. \ref{tab:event_counts} gives the number of wet events in each of the six runs, counted with the event definition in the Methods of the main text. Under $+4$~K, the count rises with CESM but falls with LUCIE-3D and ACE2.

\begin{table}[h]
\centering
\caption{Reference datasets used for training, normalization, and validation. $T_{2\mathrm{m}}$ is 2-meter temperature, $q$ specific humidity, $u$ and $v$ the horizontal wind components, and $P$ the 6-hour accumulated precipitation. Static fields are used as conditioning inputs only.}\label{tab:datasets}
\small
\begin{tabular}{@{}lp{1.7cm}lp{1.5cm}p{2.5cm}p{2.6cm}@{}}
\hline
\textbf{Dataset} & \textbf{Resolution} & \textbf{Domain} & \textbf{Time step} & \textbf{Variables used} & \textbf{Role} \\
\hline
ERA5  & $\sim$25~km (0.25\textdegree{}), 720$\times$1440 & Global & 6-hourly & $T_{2\mathrm{m}}$, $q$ (level~133), $u$, $v$ (level~83), $P$; surface geopotential (static) & Stage~1 training, normalization, and validation; initial conditions \\
HRRR  & $\sim$3~km, 960$\times$1560 & CONUS & 6-hourly & $T_{2\mathrm{m}}$, $P$; orography (static) & Stage~2 training, denormalization, and validation \\
\hline
\end{tabular}
\end{table}

\begin{table}[h]
\centering
\caption{Climate model configurations used in this study. GCM is general circulation model. Supplementary Note~3 describes the SST forcing of each model.}\label{tab:models}
\begin{tabular}{llll}
\hline
\textbf{Property} & \textbf{CESM} & \textbf{LUCIE-3D} & \textbf{ACE2} \\
\hline
Type                & Physics-based GCM & AI emulator (SFNO) & AI emulator (SFNO) \\
Grid                & 192$\times$288 & 48$\times$96 (T30 Gaussian) & 180$\times$360 (Gaussian) \\
Resolution          & $\sim$100~km ($\sim$1\textdegree) & $\sim$300~km (3.75\textdegree{}) & $\sim$100~km (1\textdegree) \\
Vertical levels     & Full atmosphere & 8 ($\sigma$-levels) & 8 \\
Output time step & 6-hourly & 6-hourly & 6-hourly \\
\hline
\end{tabular}
\end{table}

\begin{table}[h]
\centering
\caption{Number of wet events in each run over 2015--2022. Change is the $+4$~K count minus the control count, with the percentage relative to control in parentheses.}\label{tab:event_counts}
\begin{tabular}{lrrr}
\hline
\textbf{Model} & \textbf{Control} & \textbf{$+4$~K} & \textbf{Change} \\
\hline
CESM  & 68  & 82  & $+14$ ($+20.6\%$) \\
LUCIE-3D & 399 & 391 & $-8$ ($-2.0\%$) \\
ACE2  & 114 & 92  & $-22$ ($-19.3\%$) \\
\hline
\end{tabular}
\end{table}

\clearpage

\end{document}